\pdfoutput=1
\documentclass[11pt,a4paper]{article}

\usepackage[utf8]{inputenc}
\usepackage[T1]{fontenc}
\usepackage{lmodern}
\usepackage[margin=26mm,top=23mm,bottom=23mm]{geometry}
\usepackage{amsmath,amssymb,amsfonts,bm,mathtools}
\usepackage{etoolbox}
\usepackage{graphicx}
\usepackage{booktabs}
\usepackage{array}
\usepackage{xcolor}
\usepackage{cite}
\usepackage{microtype}
\usepackage[
  colorlinks=true,
  linkcolor=blue!60!black,
  citecolor=teal!70!black,
  urlcolor=blue!60!black,
  pdftitle={Emergent Axion Response in Topological Insulators at Finite Temperature and Chemical Potential},
  pdfauthor={Claudio Coriano and Rajesh R. Parwani}
]{hyperref}

\numberwithin{equation}{section}
\allowdisplaybreaks[3]

\apptocmd{\normalsize}{%
  \abovedisplayskip=8.5pt plus 2.5pt minus 2.5pt
  \belowdisplayskip=8.5pt plus 2.5pt minus 2.5pt
  \abovedisplayshortskip=5pt plus 1.5pt minus 1.5pt
  \belowdisplayshortskip=7pt plus 1.5pt minus 1.5pt
}{}{}

\newcommand{\Tr}{\operatorname{Tr}}

\newcommand{\sgn}{\operatorname{sgn}}
\newcommand{\re}{\operatorname{Re}}
\newcommand{\im}{\operatorname{Im}}
\newcommand{\dd}{\mathrm{d}}
\newcommand{\ee}{\mathrm{e}}
\newcommand{\ii}{\mathrm{i}}
\newcommand{\eff}{\mathrm{eff}}
\newcommand{\stat}{\mathrm{stat}}
\newcommand{\homog}{\mathrm{hom}}
\newcommand{\opt}{\mathrm{opt}}
\newcommand{\bulk}{\mathrm{bulk}}
\newcommand{\surf}{\mathrm{surf}}
\newcommand{\FD}{\mathrm{FD}}
\newcommand{\LLL}{\mathrm{LLL}}
\newcommand{\img}{\mathrm{img}}
\newcommand{\ax}{\mathrm{ax}}
\newcommand{\TF}{\mathrm{TF}}

\begin{document}

\begin{titlepage}
\thispagestyle{empty}
\vspace*{1.1cm}

\begin{center}
{\LARGE\bfseries
Emergent Axion Response in Topological Insulators\\[0.3em]
at Finite Temperature and Chemical Potential
}

\vspace{0.9cm}

{\large\bfseries Claudio Corian\`o$^{1,2,3}$ and Rajesh R. Parwani$^{1}$}

\vspace{0.5cm}

{\itshape\small
$^{1}$Dipartimento di Matematica e Fisica ``Ennio De Giorgi'', Universit\`a del Salento,\\
Via Arnesano, 73100 Lecce, Italy\\[0.25em]
$^{2}$INFN Sezione di Lecce, Via Arnesano, 73100 Lecce, Italy\\[0.25em]
$^{3}$CNR-Nanotec, Istituto di Nanotecnologia, Centro Ecotekne, 73100 Lecce, Italy
}

\end{center}

\vspace{0.75cm}

\begin{abstract}
\noindent
We analyze the finite-temperature and finite-chemical-potential electromagnetic response of three-dimensional topological and magnetic axion insulators with complex bulk Dirac mass. Away from neutrality, a local unitary symmetry removes all higher Landau levels from the $\theta$-odd static St\v{r}eda response at arbitrary $(T, \mu)$ and depth profile $m_5(z)$, while time reversal eliminates the $\theta$-even derivative as $B_z \to 0$. At zero temperature, we obtain a branch-free arctangent law above the bulk gap and predict a gate-induced sign reversal inside $|m_5| < |\mu| < |m|$ isolating the bulk-continuum offset $-\epsilon/(2\pi)$. We also derive the exact $(3+1)$-dimensional half-space optical Hall conductivity, recovering gapped static--optical equality, and outline the resulting theoretical signatures and conceptual probes across static charging, magneto-optics, finite-thickness caps, and dynamical axion responses.
\end{abstract}

\vspace{0.45cm}
\begin{quote}
\end{quote}

\vfill
\end{titlepage}

\clearpage
\setcounter{page}{2}

\section{Introduction}
\label{sec:intro}

Topological $\theta$-terms provide a direct link between relativistic quantum field theory and the electrodynamics of condensed-matter insulators. In quantum chromodynamics, promoting the CP-violating vacuum angle $\theta$ to a dynamical field via the Peccei--Quinn mechanism addresses the strong CP problem and motivates the axion as a dark-matter candidate \cite{PecceiQuinn1977,Weinberg1978,Wilczek1978,Sikivie1983}. In three-dimensional (3D) topological and magnetic axion insulators, integrating out band-inverted massive Dirac fermions with a complex bulk mass $m = |m|\,\ee^{\ii\theta}$---decomposed into scalar component $m_4 = |m|\cos\theta$ ($m_4 < 0$ topological, $m_4 > 0$ trivial) and $\mathcal{P},\mathcal{T}$-breaking pseudoscalar component $m_5 = |m|\sin\theta$---induces an electromagnetic axion action of the same form \cite{Wilczek1987,QiHughesZhang2008,EssinMooreVanderbilt2009,Witten2016,Nenno2020,SekineNomura2021}. When antiferromagnetic fluctuations simultaneously break spatial inversion $\mathcal{P}$ and time reversal $\mathcal{T}$, the mass phase can become a spacetime-dependent dynamical axion quasiparticle that hybridizes with electromagnetic waves into axion polaritons \cite{LiWangQiZhang2010,ZhangMn2Bi2Te5_2020,QiuEtAl2025}, and has also been discussed as a resonant medium for dark-matter axion searches \cite{Marsh2019,SchuetteEngel2021}. As emphasized in Ref.~\cite{CompanionV5}, the mass phase in such crystals defines an \emph{effective $\theta$-vacuum} rather than a fundamental gauge-winding vacuum or elementary particle.

Recent experimental advances have established several core elements of zero-temperature axion electrodynamics in solid-state systems. Quantized quantum anomalous Hall (QAH) transport is observed in magnetically doped $(\mathrm{Bi,Sb})_2\mathrm{Te}_3$ heterostructures \cite{Chang2013,ChangLiuMacDonald2023} and odd-layer $\mathrm{MnBi}_2\mathrm{Te}_4$ \cite{Otrokov2019,Deng2020}, while antiparallel zero-Hall axion-insulator states occur in magnetic sandwiches and even-layer $\mathrm{MnBi}_2\mathrm{Te}_4$ \cite{Mogi2017,Xiao2018,Liu2020}. Low-frequency Faraday and Kerr measurements resolve fine-structure-constant quantization \cite{TseMacDonald2010,Maciejko2010,Okada2016,WuArmitage2016,Dziom2017}, and semi-magnetic heterostructures isolate single-surface half-quantization \cite{Mogi2022}. Capacitive detection of magnetic-field-induced surface charge has been proposed for floating axion insulators \cite{LeiMahonCanaliMacDonald2024} and demonstrated in a QAH film \cite{LiEtAl2026}, alongside optical signatures of coherent antiferromagnetic axion modes in even-layer $\mathrm{MnBi}_2\mathrm{Te}_4$ \cite{QiuEtAl2025}.

In Ref.~\cite{CompanionV5}, the finite-temperature equilibrium axion response was investigated at charge neutrality ($\mu = 0$) by establishing the exact half-space static St\v{r}eda series via a unitary map onto the
lowest partial wave of a Dirac magnetic monopole \cite{CorianoParwani1995,GoldhaberParwaniSingh1996,Dunne1999,DunneFeinberg2000}. There we studied the neutral thermal
Compton depth, the smooth-bulk triangle susceptibility, neutral two-dimensional
optical limits, spherical-cavity neutrality, spatial compactification, cubic Wilson--Dirac lattice
corrections, and the gravitational surface thermal Hall crossover. Connecting those results to realistic doped or gated systems motivates extending the theory to nonzero chemical potential $\mu$ \cite{CorianoParwani2026}, finite optical frequency $\omega$ and broadening $\Gamma$ on the exact $(3+1)$-dimensional half-space, inhomogeneous finite-thickness magnetic surface caps $m_5(z)$, and elementary electrostatic screening \cite{NomuraNagaosa2011}.

In this work we carry out those analytical extensions and outline the conceptual signatures that distinguish them. Away from neutrality, higher Landau levels ($N \ge 1$) acquire nonzero doped density and particle--hole cancellation breaks down; we decompose the induced surface density into $\theta$-odd and $\theta$-even sectors, prove that a local mass-reversing unitary symmetry eliminates every $N \ge 1$ block from the $\theta$-odd channel at arbitrary $(T, \mu)$ and $m_5(z)$, clarify how time reversal controls the smooth $B_z \to 0$ limit versus finite-field antisymmetrization, and identify the finite-$\mu$ spatial decay scales including oscillatory Friedel tails. At zero temperature, we derive a branch-free elementary arctangent closed form above the bulk gap and predict a low-temperature gate-induced sign reversal of the equilibrium St\v{r}eda charging coefficient inside $|m_5| < |\mu| < |m|$---explicitly distinct from the transport Hall conductivity \cite{Sharapov2015,TutschkuEtAl2020}---that exposes the bare bulk-continuum contribution without heating. On the same footing, we compute the exact $(3+1)$-dimensional half-space optical Hall conductivity from the boundary Dirac resolvent, prove a Fermi-surface identity enforcing zero-temperature static--optical equality inside both gaps \cite{EssinMooreVanderbilt2009}, and express the known two-dimensional response functions \cite{Sharapov2015,TutschkuEtAl2020} as a parameter-free dual-channel curve alongside Gaussian chemical-potential fluctuations and normal-incidence thin-film optics. We also solve the step-profile half-space model for idealized finite-thickness $\mathcal{P},\mathcal{T}$-broken caps, identifying a compensating buried Callan--Harvey charge $+\epsilon/(2\pi)$ \cite{CallanHarvey1985} while distinguishing bulk pseudoscalar mass from inversion-preserving ferromagnetic exchange \cite{LiWangQiZhang2010}. 

The paper is organized as follows. Section~\ref{sec:finite_mu} develops the finite-$\mu$ half-space theory, its $\theta$-odd/even decomposition, the zero-field time-reversal constraint, and finite-$\mu$ localization lengths. Section~\ref{sec:regimes_T0} studies the three zero-temperature doping regimes, the gate-induced sign reversal, and the exact bulk-metallic arctangent law. Section~\ref{sec:optical_disorder} evaluates the 2D and exact 3D half-space optical Hall conductivities, dual-channel parametric trajectories with Gaussian puddles, and normal-incidence thin-film optics. Section~\ref{sec:proximity} analyzes step-profile caps and buried domain-wall charge dipoles. Section~\ref{sec:electrostatics} presents the conceptual order-parameter reversal projection and elementary electrostatic screening factors connecting the intrinsic St\v{r}eda coefficient to external gate charges. Section~\ref{sec:dynamical_axion} examines dynamical axion susceptibilities, bulk axion-polariton thermal renormalization, and order-of-magnitude scales for complementary observables. Section~\ref{sec:materials} provides a qualitative theoretical overview of candidate material symmetries, confounding mechanisms, and the proposed signatures. Section~\ref{sec:conclusions} concludes. Appendices~\ref{app:finite_mu_step} and~\ref{app:kubo_electrostatics} present the analytical derivations, while Appendix~\ref{app:exp_tables} collects a compact notation glossary and simplified reference tables. In illustrative SI estimates we restore $\hbar$, $c$, $v_F$, $k_B$, and $\varepsilon_0$ ($1\,\mathrm{meV}/k_B \approx 11.60\,\mathrm{K}$, $\alpha^{-1} \approx 137.04$, $\Phi_0 = h/e$, and $R_K \approx 25.81\,\mathrm{k}\Omega$), while setting $\hbar$, $v_F$, and $k_B$ to unity in analytical derivations; $v_F$ denotes the Dirac band speed and $\beta_F$ denotes the dimensionless relativistic bulk Fermi speed above the bulk gap.

\section{Finite-Chemical-Potential Half-Space Theory and \texorpdfstring{$\theta$}{theta}-Odd Projection}
\label{sec:finite_mu}

Consider a $(3+1)$-dimensional massive Dirac insulator occupying the half-space $z \le 0$ against trivial vacuum ($z > 0$), with uniform complex bulk mass $m = |m|\,\ee^{\ii\theta}$, scalar component $m_4 = |m|\cos\theta$, pseudoscalar component $m_5 = |m|\sin\theta$, bulk gap $E_g = 2|m|$, and vacuum boundary condition enforced by the involution $\mathcal{P}_{\mathrm{bc}} = \ii\alpha_z\beta$ (Sec.~4 of Ref.~\cite{CompanionV5}; we also use the depth coordinate $r = -z \ge 0$). In a weak perpendicular static magnetic field $\mathbf{B} = B_z\hat{\mathbf{z}}$, the equilibrium thermodynamic St\v{r}eda coefficient \cite{Streda1982} is defined by
\begin{equation}
\sigma_{xy}^{\stat}(\theta, T, \mu)
\equiv e \left.\frac{\partial n_{\surf}}{\partial B_z}\right|_{\mu, T}
= \frac{e^2}{2\pi h}\,\theta_{\eff}^{\stat}(\theta, T, \mu),
\label{eq:streda_def}
\end{equation}
where $n_{\surf}$ is the area-integrated induced electron number density localized near $z = 0$. For a uniform weak flux increment $\delta\Phi$ across area $A$, the fixed-$\mu$ induced surface charge reads
\begin{equation}
\frac{\delta Q_{\surf}}{e} = \frac{\theta_{\eff}^{\stat}(\theta, T, \mu)}{2\pi}\,\frac{\delta\Phi}{\Phi_0}.
\label{eq:flux_charge_basic}
\end{equation}
A compact glossary of symbols is gathered in Table~\ref{tab:symbols} of Appendix~\ref{app:exp_tables}. At charge neutrality ($\mu = 0$), $\theta_{\eff}^{\stat}(\theta, T, 0)$ obeys the exact $2\pi$-periodic series and Sommerfeld--Watson representation of Eqs.~(4.24)--(4.28) in Ref.~\cite{CompanionV5}. Below we extend that formalism to arbitrary chemical potential $\mu \in \mathbb{R}$, clarifying which Landau levels contribute and how the $\theta$-odd projection relates to the total St\v{r}eda derivative.

\subsection{\texorpdfstring{$\theta$}{theta}-Odd/Even Split, Higher Landau Levels, and the \texorpdfstring{$N = 0$}{N = 0} Map}
\label{sec:odd_even_sym}

At fixed $(T, \mu)$ and finite perpendicular field $B_z$, the total induced interface electron density decomposes uniquely into parts odd and even under reversing $\theta \to -\theta$ (equivalently flipping $m_5 \to -m_5$ at fixed $m_4$):
\begin{equation}
n_{\surf}(B_z, \theta; T, \mu)
= n_{\surf}^{\mathrm{odd}}(B_z, \theta; T, \mu)
+ n_{\surf}^{\mathrm{even}}(B_z, \theta; T, \mu),
\label{eq:nsurf_split}
\end{equation}
where
\begin{align}
n_{\surf}^{\mathrm{odd}}(B_z, \theta; T, \mu)
&\equiv \frac{1}{2}\Bigl[n_{\surf}(B_z, +\theta; T, \mu) - n_{\surf}(B_z, -\theta; T, \mu)\Bigr],
\label{eq:nsurf_odd_def}\\
n_{\surf}^{\mathrm{even}}(B_z, \theta; T, \mu)
&\equiv \frac{1}{2}\Bigl[n_{\surf}(B_z, +\theta; T, \mu) + n_{\surf}(B_z, -\theta; T, \mu)\Bigr].
\label{eq:nsurf_even_def}
\end{align}
Differentiating with respect to $B_z$ at fixed $(\mu, T)$ induces the corresponding decomposition
\begin{equation}
\sigma_{xy}^{\stat}(B_z, \theta; T, \mu)
= \sigma_{xy}^{\stat,\mathrm{odd}}(B_z, \theta; T, \mu)
+ \sigma_{xy}^{\stat,\mathrm{even}}(B_z, \theta; T, \mu).
\label{eq:sigma_split}
\end{equation}
At neutrality ($\mu = 0$), particle--hole symmetry forces $n_{\surf}^{\mathrm{even}}$ to vanish identically. Away from neutrality, ordinary doped carriers populate $n_{\surf}^{\mathrm{even}}$ across both $N = 0$ and all $N \ge 1$ Landau levels.

Projecting the half-space Dirac Hamiltonian onto planar Landau levels ($eB_z > 0$, allowing an \emph{arbitrary} depth profile $m_5(z)$ on $z \le 0$) exposes two constant, local unitary operators acting on every $4\times 4$ higher Landau-level block $H_N$ ($N \ge 1$, written explicitly in Appendix~\ref{app:finite_mu_deriv}), where the boundary projector takes the block form $\mathcal{P}_{\mathrm{bc}} = \tau_3 \otimes \sigma_2$:
\begin{align}
\mathcal{U} &= \tau_2 \otimes \sigma_1,
\label{eq:U_def}\\
\mathcal{W} &= \tau_2 \otimes \sigma_3.
\label{eq:W_def}
\end{align}
The operator $\mathcal{U}$ preserves $\mathcal{P}_{\mathrm{bc}}$ and anticommutes with $H_N$ \cite{CompanionV5},
\begin{equation}
\mathcal{U}\,H_N[m_5(z)]\,\mathcal{U}^\dagger = -H_N[m_5(z)],
\label{eq:U_action}
\end{equation}
enforcing exact $E \leftrightarrow -E$ symmetry within each block. At $\mu = 0$ this suffices to eliminate all $N \ge 1$ blocks because $\tanh[E/(2 k_B T)]$ is odd in $E$; at $\mu \neq 0$, the shifted occupation $\tanh[(E - \mu)/(2 k_B T)]$ is no longer odd in $E$, so $E \leftrightarrow -E$ pairing alone leaves nonzero carrier density in the higher levels.

What survives at \emph{arbitrary} $\mu$ is exact cancellation of every $N \ge 1$ block from the $\theta$-odd sector, enforced by the second unitary operator $\mathcal{W}$. As verified in Appendix~\ref{app:finite_mu_deriv}, $\mathcal{W}$ preserves $\mathcal{P}_{\mathrm{bc}}$ and reverses $m_5(z)$ point by point while leaving $m_4$, the kinetic terms, and the Landau coupling $\sqrt{2 N e B_z}$ unchanged:
\begin{align}
\mathcal{W}\,H_N[+m_5(z)]\,\mathcal{W}^\dagger &= H_N[-m_5(z)],
\label{eq:W_action}\\
\mathcal{W}\,\mathcal{P}_{\mathrm{bc}}\,\mathcal{W}^\dagger &= +\mathcal{P}_{\mathrm{bc}}.
\label{eq:W_pbc}
\end{align}
Because $\mathcal{W}$ is unitary and strictly local in $z$, every higher block shares the identical local density of states $\rho_N(z; E)$ for $+m_5(z)$ and $-m_5(z)$:
\begin{equation}
\rho_N(z; E)\big|_{+m_5} = \rho_N(z; E)\big|_{-m_5}
\qquad (N \ge 1,\; z \le 0).
\label{eq:rhoN_even}
\end{equation}
Hence the entire $N \ge 1$ tower resides strictly inside $n_{\surf}^{\mathrm{even}}$ and cancels identically from $n_{\surf}^{\mathrm{odd}}$ at every depth $z$, temperature $T$, chemical potential $\mu$, and field $B_z$, with the same boundary domain and a common symmetry-preserving regulator. Since the remaining lowest-level spectrum is independent of $B_z$, this odd density is exactly linear in $B_z$ at fixed model parameters. 

The remaining $N = 0$ lowest Landau level acts on two-component spinors over $r = -z \ge 0$ (setting $\hbar$ and $v_F$ to unity momentarily) according to
\begin{align}
H_{\LLL}[+m_5] &= \ii\sigma_1 \frac{\dd}{\dd r} + m_4\,\sigma_3 - m_5(r)\,\sigma_2,
\label{eq:H_LLL_def}\\
\sigma_2\,\chi(0) &= +\chi(0).
\label{eq:H_LLL_bc}
\end{align}
Because of its unpaired chiral surface mode, $H_{\LLL}$ admits no unitary symmetry reversing $m_5$ at fixed energy; instead, it obeys an exact antiunitary reflection under $\mathcal{A} = \sigma_1 K$ ($K$ denoting complex conjugation):
\begin{align}
(\sigma_1 K)\,H_{\LLL}[+m_5]\,(\sigma_1 K)^{-1} &= -H_{\LLL}[-m_5],
\label{eq:N0_antiunitary}\\
(\sigma_1 K)\,\sigma_2\,(\sigma_1 K)^{-1} &= +\sigma_2.
\label{eq:N0_antiunitary_bc}
\end{align}
The $N = 0$ local density of states therefore obeys the reflection relation
\begin{equation}
\rho_0(r; E; -\theta) = \rho_0(r; -E; +\theta).
\label{eq:rho0_sym}
\end{equation}
Measuring occupancy relative to the half-filled vacuum,
\begin{equation}
f_{\FD}(E - \mu; T) - \frac{1}{2} = -\frac{1}{2}\tanh\!\left(\frac{E - \mu}{2 k_B T}\right),
\label{eq:fFD_sym}
\end{equation}
and multiplying by the Landau degeneracy $|eB_z|/(2\pi)$ splits the $N = 0$ density into $\theta$-odd and $\theta$-even pieces:
\begin{align}
n_0^{\mathrm{odd}}(r; T, \mu; \theta)
&= -\frac{e B_z}{4\pi}\int_{-\infty}^{\infty}\dd E\,\rho_0(r; E; \theta)\,f_{\mathrm{odd}}(E; T, \mu),
\label{eq:n0_odd}\\
n_0^{\mathrm{even}}(r; T, \mu; \theta)
&= +\frac{|e B_z|}{4\pi}\int_{-\infty}^{\infty}\dd E\,\rho_0(r; E; \theta)\,f_{\mathrm{even}}(E; T, \mu),
\label{eq:n0_even}
\end{align}
governed by the opposite-parity thermal occupation weights
\begin{align}
f_{\mathrm{odd}}(E; T, \mu)
&\equiv \frac{1}{2}\left[\tanh\!\left(\frac{E + \mu}{2 k_B T}\right) + \tanh\!\left(\frac{E - \mu}{2 k_B T}\right)\right]
= f_{\FD}(-E - \mu; T) - f_{\FD}(E - \mu; T),
\label{eq:f_odd_def}\\
f_{\mathrm{even}}(E; T, \mu)
&\equiv \frac{1}{2}\left[\tanh\!\left(\frac{E + \mu}{2 k_B T}\right) - \tanh\!\left(\frac{E - \mu}{2 k_B T}\right)\right]
= f_{\FD}(E - \mu; T) + f_{\FD}(-E - \mu; T) - 1.
\label{eq:f_even_def}
\end{align}
Here $f_{\mathrm{odd}}$ is odd in $E$ and even in $\mu$---approaching $\sgn(E)\,\Theta(|E| - |\mu|)$ as $T \to 0$---whereas $f_{\mathrm{even}}$ is even in $E$, odd in $\mu$, and vanishes at neutrality.

\subsection{Exact Matsubara Series and Spectral Representation}
\label{sec:mats_sw_mu}

For a uniform bulk mass $m = |m|\,\ee^{\ii\theta}$ and no additional depth-dependent electrostatic potential, inserting the $N = 0$ surface bound state $E_b = -|m|\sin\theta$ ($\cos\theta < 0$) and bulk continuum spectral asymmetry into Eq.~\eqref{eq:n0_odd}, and deforming the contour onto the Matsubara poles (Appendix~\ref{app:finite_mu_deriv}), produces the exact, UV-finite, $2\pi$-periodic static effective axion angle (defined through the \emph{odd} part of the St\v{r}eda coefficient) in both spectral and Matsubara representations:
\begin{align}
\theta_{\eff}^{\stat}(\theta, T, \mu)
&= \pi\,f_{\mathrm{odd}}\!\left(|m|\sin\theta; T, \mu\right)\Theta(-\cos\theta)
+ \sin\theta\cos\theta \int_1^\infty \frac{\dd u}{\sqrt{u^2 - 1}}\,\frac{f_{\mathrm{odd}}\!\left(|m|u; T, \mu\right)}{u^2 - \sin^2\theta},
\label{eq:theta_eff_mu_sw}\\
&= 2 x \sin\theta \sum_{n=0}^{\infty} \re\!\left[\frac{1}{z_n^2 + x^2 + x\cos\theta\sqrt{z_n^2 + x^2}}\right],
\label{eq:theta_eff_mu_mats}
\end{align}
where $x \equiv |m|/(\pi k_B T)$, the square root sits on the principal branch ($\re\sqrt{\cdot} > 0$), and the complex-shifted Matsubara index is
\begin{equation}
z_n \equiv (2n + 1) - \frac{\ii\mu}{\pi k_B T}.
\label{eq:z_n_def}
\end{equation}
Folding the bilateral sum over $n \in \mathbb{Z}$ via $z_{-(n+1)} = -z_n^*$ yields the manifestly real, pole-free series~\eqref{eq:theta_eff_mu_mats}. At $\mu = 0$, $f_{\mathrm{odd}}(E; T, 0)$ reduces to $\tanh[E/(2 k_B T)]$, recovering the neutral formulas of Ref.~\cite{CompanionV5}. At the midpoint angles $\theta = \pm\pi/2$, the continuum integral sharpens into a half-delta peak at $u = 1$ (Appendix~\ref{app:finite_mu_deriv}), giving the continuous closed form
\begin{equation}
\theta_{\eff}^{\stat}\!\left(\pm\frac{\pi}{2}, T, \mu\right)
= \pm\frac{\pi}{2}\,f_{\mathrm{odd}}(|m|; T, \mu).
\label{eq:theta_pi2_mu}
\end{equation}

\subsection{Time-Reversal Constraint and the Smooth Zero-Field Limit}
\label{sec:TR_linear}

To relate Eq.~\eqref{eq:theta_eff_mu_mats} to the \emph{total} St\v{r}eda derivative~\eqref{eq:streda_def}, recall that time reversal $\mathcal{T}$ flips $\mathbf{B} \to -\mathbf{B}$ and $m_5 \to -m_5$ ($\theta \to -\theta$) while leaving $m_4$, $n_{\surf}$, $T$, and $\mu$ invariant:
\begin{equation}
n_{\surf}(-B_z, +\theta; T, \mu) = n_{\surf}(+B_z, -\theta; T, \mu).
\label{eq:TR_density}
\end{equation}
Combining this with Eqs.~\eqref{eq:nsurf_odd_def}--\eqref{eq:nsurf_even_def} identifies $\theta$-parity with $B_z$-parity:
\begin{align}
n_{\surf}^{\mathrm{odd}}(-B_z, \theta; T, \mu) &= -n_{\surf}^{\mathrm{odd}}(+B_z, \theta; T, \mu),
\label{eq:n_odd_B}\\
n_{\surf}^{\mathrm{even}}(-B_z, \theta; T, \mu) &= +n_{\surf}^{\mathrm{even}}(+B_z, \theta; T, \mu).
\label{eq:n_even_B}
\end{align}
The isolated $|eB_z|$ factor in Eq.~\eqref{eq:n0_even} does not create a cusp in the full even density,
\begin{equation}
n_{\surf}^{\mathrm{even}} = n_0^{\mathrm{even}} + \sum_{N=1}^{\infty} n_N,
\label{eq:nsurf_even_sum}
\end{equation}
because the unpaired $N = 0$ mode enters with half the multiplicity of each $N \ge 1$ pair, supplying the trapezoid endpoint weight $1/2$ in the Euler--Maclaurin sum and canceling the linear $|B_z|$ term at any $T > 0$ or finite broadening $\Gamma > 0$. In the smooth weak-field regime ($\hbar\omega_c \ll k_B T + \Gamma$), $n_{\surf}^{\mathrm{even}}$ begins at $\mathcal{O}(B_z^2)$ and its zero-field derivative vanishes identically:
\begin{equation}
\left.\frac{\partial n_{\surf}^{\mathrm{even}}}{\partial B_z}\right|_{B_z = 0} = 0.
\label{eq:dn_even_zero}
\end{equation}
Two statements therefore hold simultaneously: in the strict smooth limit $B_z \to 0$, Eq.~\eqref{eq:theta_eff_mu_mats} represents the \emph{complete} linear-response St\v{r}eda conductivity; at any \emph{finite} field $B_z \neq 0$ (or in the clean $T \to 0$ metallic regime with resolved Landau levels), $\partial n_{\surf}^{\mathrm{even}}/\partial B_z$ is nonzero, and antisymmetrizing under $\theta \to -\theta$ eliminates it exactly to all orders in $B_z$.

Physically, the $\theta$-odd channel isolates the intrinsic magnetoelectric contribution in this model: the polarization,
\begin{equation}
\mathbf{P} = \frac{\theta_{\eff}^{\stat}}{2\pi}\,\frac{e^2}{h}\,\mathbf{B},
\label{eq:tme_polarization}
\end{equation}
must reverse under $\mathcal{T}$, whereas $n_{\surf}^{\mathrm{even}}$ captures ordinary compressibility and orbital diamagnetism scaling with slab thickness above the bulk gap. The contribution $n_{\surf}^{\mathrm{odd}}$ is UV-finite without Dirac-sea subtraction and carries the bulk-continuum offset and static--optical separation analyzed below.

\subsection{Finite-\texorpdfstring{$\mu$}{mu} Spatial Localization and Friedel Tails}
\label{sec:spatial_decay_mu}

At neutrality ($\mu = 0$), the induced charge density decays exponentially into the bulk over the thermal Compton depth $\xi_T$ of Ref.~\cite{CompanionV5} (typically a few nanometers for $|m| \sim 100\,\mathrm{meV}$, or tens of nanometers in narrow-gap systems with $|m| \sim 5\,\mathrm{meV}$). Away from neutrality, that neutral expression ceases to apply because the Matsubara decay constants entering the reflected $N = 0$ resolvent become complex:
\begin{equation}
\kappa_n = \frac{\sqrt{|m|^2 + (\omega_n - \ii\mu)^2}}{\hbar v_F},
\qquad \re\kappa_n > 0.
\label{eq:kappa_n_mu}
\end{equation}
The asymptotic decay length $(2\re\kappa_0)^{-1}$ therefore depends explicitly on $\mu$. Inside the surface-metallic, bulk-gapped window $|m_5| < |\mu| < |m|$ at low temperature, emptying or filling the surface bound state removes the neutrality cancellation of its continuum partner and unmasks a slower intermediate bound-state tail of length
\begin{equation}
\xi_b = \frac{\hbar v_F}{2 |m| |\cos\theta|}
\label{eq:xi_bound_tail}
\end{equation}
prior to the ultimate complex $n = 0$ pole tail $(2\re\kappa_0)^{-1}$ (whose thermal prefactor vanishes as $T \to 0$). Above the bulk gap ($|\mu| > |m|$), $\im\kappa_n$ tracks the bulk Fermi wavevector $k_F$, generating oscillatory $2 k_F$ Friedel depth tails damped over the thermal length
\begin{align}
\xi_{\mathrm{th}} &= \frac{\hbar v_F\,\beta_F}{2\pi k_B T},
\label{eq:xi_th_friedel}\\
\beta_F &\equiv \frac{\sqrt{\mu^2 - |m|^2}}{|\mu|} \in (0, 1).
\label{eq:betaF_def}
\end{align}
As $T \to 0$, these Friedel oscillations cross over to an algebraic $1/|z|$ envelope while leaving the total depth-integrated $\theta$-odd surface charge strictly finite.

\section{Zero-Temperature Regimes, Bulk-Metallic Closed Form, and Gate-Induced Sign Reversal}
\label{sec:regimes_T0}

Taking $T \to 0$ in Eq.~\eqref{eq:theta_eff_mu_sw} via the step limit of $f_{\mathrm{odd}}$ (namely $\sgn(E)\,\Theta(|E| - |\mu|)$) partitions the chemical-potential axis into three distinct regimes demarcated by the surface half-gap $|m_5| = |m||\sin\theta|$ and bulk half-gap $|m|$: fully gapped (Regime~I), surface-metallic and bulk-gapped (Regime~II), and bulk-metallic (Regime~III).

\subsection{Piecewise Structure and Regime~II Gate-Induced Sign Reversal}
\label{sec:sign_reversal}

For arbitrary $\theta \in (-\pi, \pi)$ (extended $2\pi$-periodically, vanishing at $\theta = 0, \pm\pi$), Eq.~\eqref{eq:theta_eff_mu_sw} yields
\begin{equation}
\theta_{\eff}^{\stat}(\theta, 0, \mu) =
\begin{cases}
\theta, & |\mu| < |m||\sin\theta|,\\[0.45em]
\theta - \pi\sgn(\sin\theta)\,\Theta(-\cos\theta), & |m||\sin\theta| < |\mu| < |m|,\\[0.45em]
\sin\theta\cos\theta \displaystyle\int_{|\mu|/|m|}^{\infty}\frac{\dd u}{\sqrt{u^2 - 1}\,(u^2 - \sin^2\theta)}, & |\mu| > |m|.
\end{cases}
\label{eq:T0_piecewise}
\end{equation}
For $\cos\theta \neq 0$, the Regime~II plateau equals $\arctan(\tan\theta)$, matching the full bulk scattering integral from $u = 1$ to $\infty$. In the trivial phase ($\cos\theta > 0$), no surface bound state exists and Regimes~I and~II fuse onto $\theta$. In the inverted topological phase ($\cos\theta < 0$), crossing $|\mu| = |m_5|$ suppresses the bound state and produces a quantized jump of magnitude $\pi$ in $\theta_{\eff}^{\stat}$, i.e.\ $e^2/(2h)$ in $\sigma_{xy}^{\stat}$.

In the topological sector $\theta = \pi - \epsilon \in (\pi/2, \pi)$ ($0 < \epsilon < \pi/2$, $|m_5| = |m|\sin\epsilon$), gating $|\mu|$ out of the surface gap while remaining inside the bulk gap drives an abrupt \textbf{sign reversal} of the equilibrium St\v{r}eda coefficient:
\begin{equation}
\sigma_{xy}^{\stat}(\pi - \epsilon, 0, \mu)
= \begin{cases}
+\dfrac{e^2}{2h}\left(1 - \dfrac{\epsilon}{\pi}\right), & |\mu| < |m_5|,\\[0.75em]
-\dfrac{e^2}{2h}\,\dfrac{\epsilon}{\pi}, & |m_5| < |\mu| < |m|.
\end{cases}
\label{eq:bulk_sign_reversal}
\end{equation}
This result uses the positive-real infinite-mass vacuum boundary condition specified in Section~\ref{sec:finite_mu}; surface potentials, band bending or additional Hall bands can change both the thresholds and the metallic coefficient, and the plateau is tied to the stated boundary \cite{ArmitageWu2019}. Thermal corrections are small only away from both the surface and bulk thresholds:
\begin{equation*}
k_BT\ll\min\bigl(|\mu|-|m_5|,\,|m|-|\mu|\bigr).
\end{equation*}
Once $|\mu| > |m_5|$, the surface bound-state term drops out (in the zero-field polarization bubble, orbital magnetization cancels the Berry-curvature contribution \cite{Dunne1999,Sharapov2015,TutschkuEtAl2020}), exposing the bare 3D bulk-continuum offset $-\epsilon/(2\pi)$.

Throughout any metallic regime ($|\mu| > |m_5|$), $\sigma_{xy}^{\stat}$ is strictly the \emph{equilibrium thermodynamic St\v{r}eda charging coefficient}~\eqref{eq:streda_def}, not the transport or optical Hall conductivity. For comparison, the static ($\omega = 0$ then $\mathbf{q} \to \mathbf{0}$) and clean homogeneous ($\mathbf{q} = \mathbf{0}$ then $\omega \to 0$) ratios of a pure $(2+1)$-dimensional massive Dirac cone, normalized to the zero-temperature surface Hall conductivity $\sigma_{xy}(0)$ of magnitude $e^2/(2h)$ and sign $\sgn(m_5)$, follow Eqs.~(37)--(38) of Ref.~\cite{Sharapov2015} (see also Refs.~\cite{TutschkuEtAl2020,CompanionV5}):
\begin{align}
R_{\stat}^{\mathrm{2D}}(T, \mu) &= f_{\mathrm{odd}}(|m_5|; T, \mu)
\;\xrightarrow{\;T \to 0\;}\; \Theta(|m_5| - |\mu|),
\label{eq:R_stat_2d_mu}\\
R_{\homog}^{\mathrm{2D}}(T, \mu) &= \int_{|m_5|}^{\infty} \frac{|m_5|\,\dd E}{E^2}\,f_{\mathrm{odd}}(E; T, \mu)
\;\xrightarrow{\;T \to 0\;}\; \frac{|m_5|}{\max(|m_5|, |\mu|)}.
\label{eq:R_hom_2d_mu}
\end{align}
A pure 2D surface therefore drops strictly to zero above $|m_5|$ instead of turning negative, while its homogeneous optical response decays slowly as $|m_5|/|\mu|$. As shown in Section~\ref{sec:kubo_optical}, the exact 3D homogeneous optical angle likewise stays strictly positive throughout Regime~II even as $\sigma_{xy}^{\stat}$ turns negative.

\begin{figure}[t]
\centering
\includegraphics[width=0.88\textwidth]{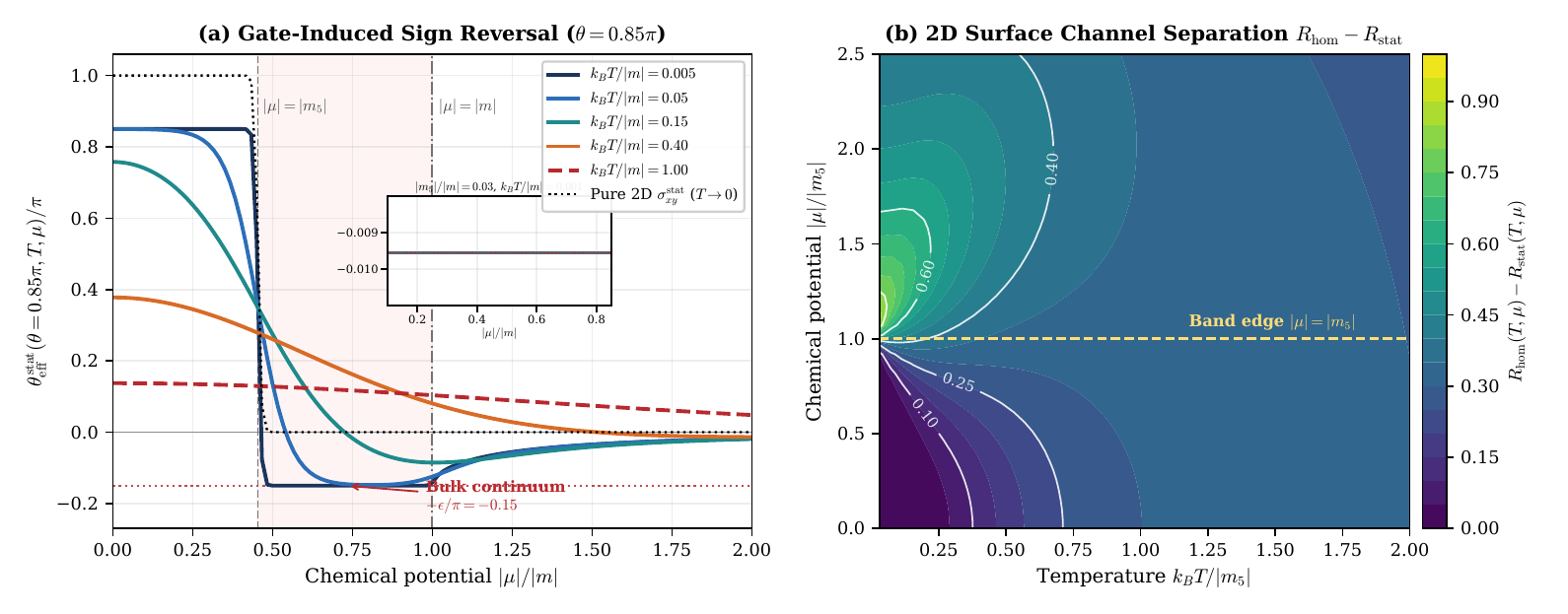}
\caption{\textbf{Finite-$\mu$ half-space response and 2D channel separation.} (a) Exact static effective axion angle $\theta_{\eff}^{\stat}/\pi$ at $\theta = 0.85\pi$ from Eq.~\eqref{eq:theta_eff_mu_sw} versus $|\mu|/|m|$ across five temperatures ($\sin 0.85\pi \approx 0.45$). The inset shows the small plateau at $|m_5|/|m|=0.03$ and $k_BT/|m|=0.001$. Gating into $|m_5| < |\mu| < |m|$ reverses the sign onto the negative bulk-continuum plateau $-\epsilon/\pi = -0.15$ (red dotted), whereas a pure 2D cone drops to zero (black dotted). Above $|\mu| = |m|$, the zero-temperature curve follows Eq.~\eqref{eq:regime3_arctan}. (b) Contour map of $R_{\homog}^{\mathrm{2D}} - R_{\stat}^{\mathrm{2D}}$ from Eqs.~\eqref{eq:R_stat_2d_mu}--\eqref{eq:R_hom_2d_mu}, peaking just above $|\mu| = |m_5|$ even as $T \to 0$.}
\label{fig:finite_mu}
\end{figure}

Figure~\ref{fig:finite_mu}(a) illustrates this behavior at $\theta = 0.85\pi$ ($\epsilon = 0.15\pi$); this large phase offset is not a material estimate. At low temperature ($k_B T \ll |m_5|$), $\theta_{\eff}^{\stat}/\pi$ jumps from $+0.85$ onto the flat negative plateau $-0.15$ across the surface-metallic window, and a clear negative dip persists even at $k_B T/|m| = 0.15$. Low-temperature gating thus isolates the bulk-continuum term $-\epsilon$ without heating above the bulk gap, avoiding both thermal demagnetization and 3D Debye screening. Meanwhile, Fig.~\ref{fig:finite_mu}(b) shows that even in a purely 2D surface system, sweeping $|\mu|$ past $|m_5|$ at low temperature yields an $\mathcal{O}(1)$ contrast between $R_{\homog}^{\mathrm{2D}} \approx 1$ and $R_{\stat}^{\mathrm{2D}} \to 0$ well below any magnetic ordering temperature \cite{LiEtAl2026}.

For a small uniform bulk mass ratio,
\begin{equation}
\frac{\epsilon}{\pi}=\frac{\arcsin r}{\pi},
\qquad r\equiv\frac{|m_5|}{|m|}.
\label{eq:small_mass_plateau}
\end{equation}
At $r=0.03$, the plateau magnitude is $0.00955$ in $e^2/(2h)$ units. Margins of $7k_BT$ at both thresholds bound its thermal error by $9.3\times10^{-4}$. For Gaussian chemical-potential puddles of width $\sigma_\mu$, a mean $|\mu_0|$ at least $3.2\sigma_\mu$ above $|m_5|$ bounds the in-gap fraction by $6.9\times10^{-4}$; the bulk tail must also be negligible. These bounds share one error budget, below $9.6\times10^{-4}$ for ten-percent plateau resolution.

\subsection{Exact Branch-Free Arctangent Closed Form in Regime~III}
\label{sec:regime3_closed}

Above the bulk Dirac gap ($|\mu| > |m|$), bulk states form a spherical Fermi sea with dimensionless relativistic Fermi speed $\beta_F$ (Eq.~\eqref{eq:betaF_def}). Setting $u = (1 - v^2)^{-1/2}$ maps the Regime~III integral in Eq.~\eqref{eq:T0_piecewise} onto an elementary rational integral over $v \in [\beta_F, 1)$ (Appendix~\ref{app:regime3_int}), yielding a globally continuous, branch-free closed form valid for all $\theta \in \mathbb{R}$ and $|\mu| > |m|$:
\begin{equation}
\theta_{\eff}^{\stat}(\theta, 0, \mu)
= \arctan\!\left[
  \frac{(1 - \beta_F)\sin\theta\cos\theta}{\cos^2\theta + \beta_F\sin^2\theta}
\right]
\qquad (|\mu| > |m|).
\label{eq:regime3_arctan}
\end{equation}
Because $\beta_F \in (0, 1)$, the denominator satisfies $\cos^2\theta + \beta_F\sin^2\theta \ge \beta_F > 0$ for all real $\theta$, keeping the argument finite and strictly on the principal branch $(-\pi/2, \pi/2)$ of $\arctan$. Representative numerical values are listed in Table~\ref{tab:regime3_vals} of Appendix~\ref{app:exp_tables}.

Four analytical features emerge immediately from Eq.~\eqref{eq:regime3_arctan} (derived in Appendix~\ref{app:regime3_int}):
\begin{enumerate}
\item \emph{Threshold matching and zeros:} As $|\mu| \to |m|^+$ ($\beta_F \to 0^+$), Eq.~\eqref{eq:regime3_arctan} tends smoothly to $\arctan(\tan\theta)$ for $\cos\theta \neq 0$, matching Regime~II continuously. At $\theta = 0, \pm\pi/2, \pm\pi$, it vanishes identically for all $|\mu| > |m|$ (agreeing with Eq.~\eqref{eq:theta_pi2_mu}).
\item \emph{Emergent $\pi$-periodicity:} Without the $2\pi$-periodic surface bound state, shifting $\theta \to \theta + \pi$ leaves $\sin\theta\cos\theta$, $\cos^2\theta$, and $\sin^2\theta$ invariant:
\begin{equation}
\theta_{\eff}^{\stat}(\theta + \pi, 0, \mu) = \theta_{\eff}^{\stat}(\theta, 0, \mu)
\qquad (|\mu| > |m|),
\label{eq:pi_periodicity}
\end{equation}
while remaining odd under $\theta \to -\theta$. A zero-temperature bulk-doped Dirac metal thus carries opposite signs in the trivial quadrant $(0, \pi/2)$ and topological quadrant $(\pi/2, \pi)$.
\item \emph{Exact angular extremum:} At fixed $\beta_F$, the positive peak angle $\theta_\star \in (\pi/4, \pi/2)$ (mirrored by a negative peak at $\pi - \theta_\star$) and maximum magnitude are
\begin{align}
\theta_\star(\beta_F) &= \arctan\!\left(\beta_F^{-1/2}\right),
\label{eq:theta_star_r3}\\
\bigl|\theta_{\eff}^{\stat}\bigr|_{\max} &= \frac{\pi}{2} - 2\arctan\!\left(\sqrt{\beta_F}\right),
\label{eq:theta_max_r3}
\end{align}
drifting from $\theta_\star \to \pi/2$ (height $\pi/2$) at threshold to $\theta_\star \to \pi/4$ at large doping.
\item \emph{Inverse-square high-doping decay:} Expanding $\beta_F$ for $|\mu| \gg |m|$ yields
\begin{equation}
\theta_{\eff}^{\stat}(\theta, 0, \mu)
= \frac{|m|^2}{4\mu^2}\sin(2\theta)
+ \frac{|m|^4}{16\mu^4}\sin(2\theta)\bigl(2 - \cos 2\theta\bigr)
+ \mathcal{O}\!\left(\frac{|m|^6}{\mu^6}\right).
\label{eq:regime3_high_mu}
\end{equation}
Unlike a pure 2D Dirac cone (which vanishes identically once $|\mu| > |m_5|$), the 3D half-space retains an $\mathcal{O}(|m|^2/\mu^2)\sin(2\theta)$ tail from high-energy bulk scattering states above the Fermi surface.
\end{enumerate}

\subsection{Physical Considerations in the Metallic Regimes}
\label{sec:metallic_caveats}

Three physical effects enter once $|\mu|$ exceeds $|m_5|$. First, surface compressibility jumps to the metallic Dirac value (Eq.~\eqref{eq:cq_asymptotics}). A uniform bulk $m_5$ also gaps the side facets, so metallic connections between faces cannot be assumed. The single-interface coefficient~\eqref{eq:bulk_sign_reversal} must be distinguished from the response of both faces. Above the bulk gap (Regime~III), bulk 3D screening also attenuates static fields, making Regime~II ($|m_5| < |\mu| < |m|$) the much cleaner target.

Second, accessing the smooth zero-field derivative~\eqref{eq:dn_even_zero} requires weak enough magnetic fields that surface Landau levels remain unresolved, $\hbar\omega_c^{\surf} \ll k_B T + \Gamma$, where the characteristic Dirac magnetic energy scale is
\begin{equation}
E_B = \sqrt{2 e B_0 \hbar v_F^2}.
\label{eq:mag_energy_scale}
\end{equation}
At $B_0 \sim 1\,\mathrm{mT}$ and $v_F = 5\times 10^5\,\mathrm{m/s}$, $E_B \approx 0.6\,\mathrm{meV}$ (giving surface level spacings of order $0.1\,\mathrm{meV}$ for $|m_5| \sim 1\,\mathrm{meV}$), so millikelvin measurements rely on modest disorder broadening or smaller modulation amplitudes.

Third, realistic crystalline bands include weak quadratic particle--hole asymmetry $D k_\parallel^2\mathbb{I}$. For $|\eta_D|E_*\ll1$, with $\eta_D=D/(\hbar v_F)^2$, the leading surface-cone correction to the smooth-field coefficient is
\begin{equation}
\frac{\delta\sigma_{xy,\surf}^{\stat,\mathrm{odd}}}{e^2/(2h)}
=2m_5\eta_D f_{\mathrm{even}}(|m_5|;T,\mu)
+\mathcal O(\eta_D^2 E_*^2),
\qquad E_*=\max(|m_5|,|\mu|,k_BT).
\label{eq:ph_asymmetry_correction}
\end{equation}
This correction is zeroth order in $B_z$, vanishes at neutrality and throughout the gap at $T=0$, and can compete with the continuum offset. Averaging at matched $+\mu$ and $-\mu$ cancels the term linear in $D$, provided both lie in the same surface-metallic, bulk-gapped window; higher-order corrections remain.

\section{Optical Hall Conductivity, Exact 3D Matching, and Thin-Film Polarimetry}
\label{sec:optical_disorder}

The clean neutral homogeneous limit $R_{\homog}^{\mathrm{2D}}(T, 0)$---with high-temperature logarithmic constant $c_0 \approx 0.790$ (Eqs.~(5.8)--(5.9) of Ref.~\cite{CompanionV5})---governs the collisionless window $\Gamma \ll \hbar\omega \ll |m_5|, k_B T$. Here we extend the optical response to finite frequency $\omega$, broadening $\Gamma$, and chemical potential $\mu$, compute the exact $(3+1)$-dimensional half-space optical Hall conductivity, and analyze dual-channel parametric trajectories, charge puddles, and thin-film optics.

\subsection{2D and Exact \texorpdfstring{$(3+1)$}{(3+1)}-Dimensional Half-Space Optical Conductivities}
\label{sec:kubo_optical}

\begin{figure}[t]
\centering
\includegraphics[width=0.88\textwidth]{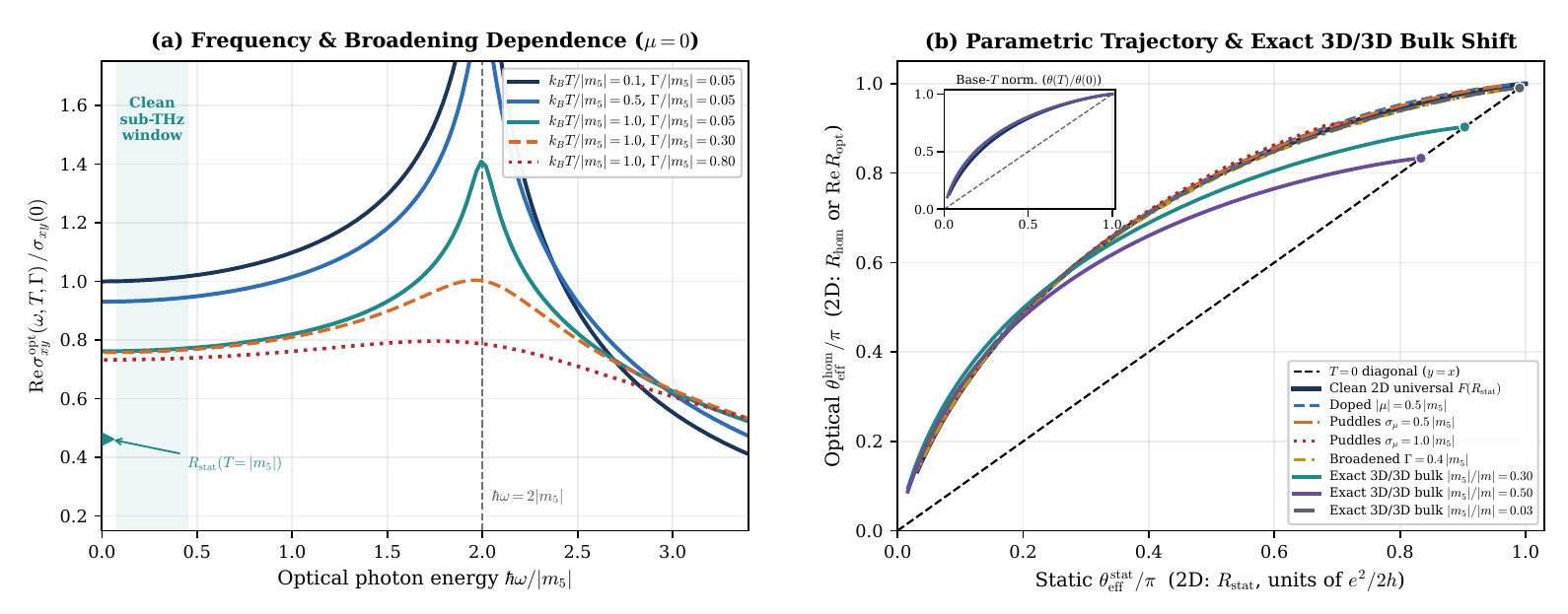}
\caption{\textbf{Optical dispersion, puddle robustness, and exact 3D/3D parametric trajectories.} (a) Normalized optical Hall conductivity $\re R_{\opt}^{\mathrm{2D}}$ from Eq.~\eqref{eq:R_opt_exact} at $\mu = 0$ versus $\hbar\omega/|m_5|$. For $\Gamma\ll\hbar\omega$ in the shaded sub-THz window, it approaches $R_{\homog}^{\mathrm{2D}}(T, 0)$, well above $R_{\stat}^{\mathrm{2D}}$ (triangle at $k_B T = |m_5|$). (b) Universal 2D curve $R_{\homog} = F(R_{\stat})$ (Eq.~\eqref{eq:universal_curve}, navy) compared with doped, Gaussian-puddle-averaged, and broadened 2D curves, plus the exact 3D/3D uniform-bulk trajectories, including $|m_5|/|m|=0.03$ (Eqs.~\eqref{eq:theta_eff_mu_mats} and~\eqref{eq:theta_opt_3d_exact}) ending on the $T = 0$ diagonal (filled circles). \emph{Inset:} base-$T$-normalized exact 3D/3D trajectories $\theta_{\eff}(T)/\theta_{\eff}(0)$.}
\label{fig:optical_disorder}
\end{figure}

Evaluating the one-loop $(2+1)$-dimensional parity-odd polarization bubble at $\mathbf{q} = \mathbf{0}$ and retarded frequency $z = \hbar\omega + \ii\Gamma$ (Appendix~\ref{app:kubo_opt_deriv}) generalizes $R_{\homog}^{\mathrm{2D}}$ to
\begin{equation}
R_{\opt}^{\mathrm{2D}}(\omega, T, \mu, \Gamma)
\equiv \frac{\sigma_{xy}^{\opt,\mathrm{2D}}}{\sigma_{xy}(0)}
= \int_1^\infty \frac{\dd u}{u^2}\,\frac{f_{\mathrm{odd}}\!\left(|m_5|u; T, \mu\right)}{1 - \bigl[z / (2|m_5|u)\bigr]^2}.
\label{eq:R_opt_exact}
\end{equation}
At $T = 0$, $\mu = 0$, and $\Gamma \to 0^+$ ($\hbar\omega < 2|m_5|$), Eq.~\eqref{eq:R_opt_exact} reproduces the zero-temperature Dirac magneto-optical law \cite{TseMacDonald2010},
\begin{equation}
R_{\opt}^{\mathrm{2D}}(\omega, 0, 0, 0^+)
= \frac{2|m_5|}{\hbar\omega}\,\operatorname{artanh}\!\left(\frac{\hbar\omega}{2|m_5|}\right)
= 1 + \frac{1}{3}\left(\frac{\hbar\omega}{2|m_5|}\right)^2 + \cdots,
\label{eq:tse_macdonald_lim}
\end{equation}
with a logarithmic peak at $\hbar\omega = 2|m_5|$ and above-threshold absorptive part $\pi|m_5|/(\hbar\omega)$. For $\hbar\omega, \Gamma \ll 2|m_5|$ at neutrality,
\begin{equation}
\re R_{\opt}^{\mathrm{2D}}(\omega, T, 0, \Gamma)
= R_{\homog}^{\mathrm{2D}}(T, 0)
+ \frac{(\hbar\omega)^2 - \Gamma^2}{4|m_5|^2}\int_1^\infty \frac{\dd u}{u^4}\tanh\!\left(\frac{|m_5|u}{2 k_B T}\right)
+ \mathcal{O}\!\left(\frac{|z|^4}{16|m_5|^4}\right).
\label{eq:R_opt_low_w}
\end{equation}
In the sub-gap window $\hbar\omega\lesssim0.45\,|m_5|$ (shaded band in Fig.~\ref{fig:optical_disorder}(a)), the clean frequency dispersion is small. A collisionless interpretation additionally requires $\Gamma\ll\hbar\omega$. Introducing $\Gamma$ solely in the retarded frequency rounds the resonance but omits impurity vertex corrections; it does not establish a quantitative disordered response when that separation is absent. Transport mobility does not determine $\Gamma$; magnetic order and disorder must be characterized at the comparison temperature.

For a \emph{uniform-bulk} axion insulator, pairing the full 3D static angle~\eqref{eq:theta_eff_mu_sw} with the 2D optical function~\eqref{eq:R_opt_exact} is inconsistent: at $T = 0$ with $\mu$ inside both gaps, the static and low-frequency homogeneous limits of the same gapped interface must coincide at $\theta\,e^2/(2\pi h)$ \cite{EssinMooreVanderbilt2009}. Computing the exact $(3+1)$-dimensional half-space parity-odd Kubo bubble at $\mathbf{q}_\parallel = \mathbf{0}$ from the boundary Dirac resolvent (Appendix~\ref{app:kubo_3d_halfspace}) gives
\begin{align}
\sigma_{xy}^{\opt,\mathrm{3D}}(\theta, \omega, T, \mu, \Gamma)
&= \frac{e^2}{2\pi h}\,\theta_{\eff}^{\opt,\mathrm{3D}}(\theta, \omega, T, \mu, \Gamma),
\label{eq:sigma_opt_3d_def}\\
\theta_{\eff}^{\opt,\mathrm{3D}}(\theta, \omega, T, \mu, \Gamma)
&= \int_0^\infty \frac{|m|\sin\theta\,\dd E}{E^2 - (\hbar\omega + \ii\Gamma)^2/4}\,\phi(E; \theta)\,f_{\mathrm{odd}}(E; T, \mu),
\label{eq:theta_opt_3d_exact}
\end{align}
with piecewise spectral phase ($\operatorname{atan2}(y, x) \in (0, \pi)$ for $y > 0$)
\begin{equation}
\begin{aligned}
\phi(E; \theta) &= \pi\,\Theta(-\cos\theta)\,\Theta(E - |m_5|)\,\Theta(|m| - E) \\[0.25em]
&\quad + \operatorname{atan2}\!\left(\sqrt{E^2 - |m|^2},\,|m|\cos\theta\right)\Theta(E - |m|).
\end{aligned}
\label{eq:phi_3d_def}
\end{equation}
Expressing $\operatorname{atan2}$ via the principal branch $\arctan \in (-\pi/2, \pi/2)$ splits the response transparently into the 2D surface mode plus a 3D bulk-continuum integral (for $\cos\theta \neq 0$):
\begin{equation}
\begin{aligned}
\theta_{\eff}^{\opt,\mathrm{3D}}(\theta, \omega, T, \mu, \Gamma)
&= \pi\sgn(m_5)\,\Theta(-\cos\theta)\,R_{\opt}^{\mathrm{2D}}(\omega, T, \mu, \Gamma) \\
&\quad + \int_{|m|}^\infty \frac{|m|\sin\theta\,\dd E}{E^2 - (\hbar\omega + \ii\Gamma)^2/4}\,
\arctan\!\left(\frac{\sqrt{E^2 - |m|^2}}{|m|\cos\theta}\right) f_{\mathrm{odd}}(E; T, \mu).
\end{aligned}
\label{eq:theta_opt_3d_split}
\end{equation}
At $\theta = \pm\pi/2$, this simplifies continuously to
\begin{equation}
\theta_{\eff}^{\opt,\mathrm{3D}}\!\left(\pm\frac{\pi}{2}, \omega, T, \mu, \Gamma\right)
= \pm\frac{\pi}{2}\int_{|m|}^\infty \frac{|m|\,\dd E}{E^2 - z^2/4}\,f_{\mathrm{odd}}(E; T, \mu).
\label{eq:theta_opt_3d_pi2}
\end{equation}

In the clean homogeneous limit ($\omega \to 0$, $\Gamma \to 0^+$), integrating $\dd E/E^2$ by parts in Eq.~\eqref{eq:theta_opt_3d_exact} (Appendix~\ref{app:kubo_3d_halfspace}) establishes an exact Fermi-surface identity linking the optical and static angles at all $T > 0$ and $\mu \in \mathbb{R}$:
\begin{equation}
\theta_{\eff}^{\homog,\mathrm{3D}}(\theta, T, \mu) - \theta_{\eff}^{\stat,\mathrm{3D}}(\theta, T, \mu)
= \int_0^\infty \dd E\,\frac{|m|\sin\theta}{E}\,\phi(E; \theta)\,\frac{\partial f_{\mathrm{odd}}(E; T, \mu)}{\partial E}.
\label{eq:ibp_3d_identity}
\end{equation}
Four exact consequences follow directly:
\begin{enumerate}
\item \emph{Zero-temperature difference and gapped equality:} As $T \to 0$,
\begin{equation}
\theta_{\eff}^{\homog,\mathrm{3D}}(\theta, 0, \mu) - \theta_{\eff}^{\stat,\mathrm{3D}}(\theta, 0, \mu)
= \frac{|m|\sin\theta}{|\mu|}\,\phi(|\mu|; \theta).
\label{eq:ibp_3d_T0}
\end{equation}
At $\mu=0$ the right-hand side is defined by continuity. Whenever $\mu$ sits inside both gaps ($\phi = 0$), both conductivities recover the gapped equality \cite{EssinMooreVanderbilt2009}:
\begin{equation}
\sigma_{xy}^{\homog,\mathrm{3D}}(\theta, 0, \mu)
= \sigma_{xy}^{\stat,\mathrm{3D}}(\theta, 0, \mu)
= \frac{e^2}{2\pi h}\,\theta.
\label{eq:gapped_T0_3d_eq}
\end{equation}
\item \emph{Shared sub-bulk-gap offset:} For $k_B T \ll |m|-|\mu|$ ($\theta = \pi - \epsilon$), the bulk continuum subtracts $-\epsilon/\pi$ identically from both channels up to exponentially small thermal corrections:
\begin{align}
\sigma_{xy}^{\stat,\mathrm{3D}} &\;\simeq\; \frac{e^2}{2h}\left[R_{\stat}^{\mathrm{2D}}(T, \mu) - \frac{\epsilon}{\pi}\right],
\label{eq:subgap_3d_matching}\\
\sigma_{xy}^{\homog,\mathrm{3D}} &\;\simeq\; \frac{e^2}{2h}\left[R_{\homog}^{\mathrm{2D}}(T, \mu) - \frac{\epsilon}{\pi}\right].
\label{eq:subgap_3d_matching_hom}
\end{align}
\item \emph{Metallic regimes ($T \to 0$):} Inside $|m_5| < |\mu| < |m|$ ($\theta = \pi - \epsilon$),
\begin{equation}
\theta_{\eff}^{\homog,\mathrm{3D}}(\pi - \epsilon, 0, \mu) = \pi\,\frac{|m_5|}{|\mu|} - \epsilon > 0
\label{eq:metallic_3d_surf}
\end{equation}
stays strictly positive (since $\pi\sin\epsilon > \epsilon$), contrasting with the negative static plateau $-\epsilon$. For $|\mu| \gg |m|$, the homogeneous angle decays one power slower than Eq.~\eqref{eq:regime3_high_mu}:
\begin{equation}
\theta_{\eff}^{\homog,\mathrm{3D}}(\theta, 0, \mu) \;\simeq\; \frac{\pi}{2}\,\frac{|m|}{|\mu|}\sin\theta.
\label{eq:metallic_3d_bulk}
\end{equation}
\item \emph{High-temperature ratio ($\mu = 0$):} For $k_B T \gg |m|$,
\begin{equation}
\frac{\theta_{\eff}^{\homog,\mathrm{3D}}(\theta, T, 0)}{\theta_{\eff}^{\stat,\mathrm{3D}}(\theta, T, 0)}
\;\simeq\; \ln\!\left(\frac{2 k_B T}{|m|}\right) + c_0 + \Delta c(\theta),
\label{eq:highT_3d_ratio}
\end{equation}
with $\Delta c(\pi/2) = 0$.
\end{enumerate}

\subsection{Universal 2D Curve, Puddle Robustness, and Exact 3D/3D Shift}
\label{sec:universal_robustness}

At neutrality ($\mu = 0$), eliminating $u = |m_5|/(2 k_B T)$ between the known response functions~\eqref{eq:R_stat_2d_mu} and~\eqref{eq:R_hom_2d_mu} \cite{Sharapov2015,TutschkuEtAl2020} gives their \textbf{parameter-free 2D universal trajectory}:
\begin{equation}
R_{\homog} = F(R_{\stat}) \equiv R_{\stat} + \operatorname{artanh}(R_{\stat})\int_{\operatorname{artanh}(R_{\stat})}^{\infty}\frac{\dd v}{v\cosh^2 v}.
\label{eq:universal_curve}
\end{equation}
Because $u(T)$ drops out identically, plotting $R_{\homog}(T)$ against $R_{\stat}(T)$ cancels both the bare magnitude of $|m_5|$ and any spatially uniform, monotonic thermal softening $m_5(T)$.

To estimate the impact of slowly varying electrostatic potential puddles of mean $\mu_0$ and width $\sigma_\mu$ (often comparable to $|m_5|$ in magnetically doped films \cite{ChangLiuMacDonald2023}), we average locally over a Gaussian distribution:
\begin{equation}
\overline{R}_{\alpha}(T; \mu_0, \sigma_\mu) = \frac{1}{\sqrt{2\pi}\sigma_\mu}\int_{-\infty}^{\infty} \dd\mu\;\exp\!\left[-\frac{(\mu - \mu_0)^2}{2\sigma_\mu^2}\right] R_{\alpha}^{\mathrm{2D}}(T, \mu),
\qquad \alpha \in \{\stat, \homog\}.
\label{eq:puddle_average}
\end{equation}
Figure~\ref{fig:optical_disorder}(b) highlights two central lessons. First, moderate doping ($|\mu_0| \lesssim 0.5\,|m_5|$), Gaussian puddles ($\sigma_\mu \le |m_5|$), and broadening ($\Gamma \lesssim 0.4\,|m_5|$) depress each channel individually at fixed $T$, yet displace the pair $(\overline{R}_{\stat}, \overline{R}_{\homog})$ nearly \emph{along} $F(R_{\stat})$, remaining within about $0.015$ of Eq.~\eqref{eq:universal_curve} across $R_{\stat} \in [0.1, 0.85]$. This represents numerical robustness within the tested Gaussian distributions and local-density averaging approximation~\eqref{eq:puddle_average}, rather than an exact mathematical invariance (unlike uniform $m_5(T)$ softening): strongly skewed landscapes, non-local scattering, or $\sigma_\mu \gg |m_5|$ at $T \to 0$ bend the trajectory upward.

Spatial gap fluctuations have been observed \cite{LeeEtAl2015MassDisorder}. Gaussian averaging over signed $m_5$ with mean $\bar m_5>0$ and width $\sigma_m$, in fixed $e^2/(2h)$ units, gives deviations from Eq.~\eqref{eq:universal_curve} of $-0.0107$ and $-0.0487$ at $k_BT/\bar m_5=0.5$ for $\sigma_m/\bar m_5=0.3$ and $0.5$, respectively. The quadrature is split at $m_5=0$; this local average excludes domain-wall transport. Second, in absolute $e^2/(2h)$ units the consistent \emph{exact 3D/3D} uniform-bulk trajectories terminate on the $T = 0$ diagonal at $(1 - \epsilon/\pi, 1 - \epsilon/\pi)$---for example $(0.90, 0.90)$ at $|m_5|/|m| = 0.30$ and $(5/6, 5/6)$ at $|m_5|/|m| = 0.50$---lying roughly $0.08$ and $0.12$ \emph{below} $F(R_{\stat})$. As temperature rises they cross above $F$ near $k_B T/|m_5| \approx 1.3$ and $1.8$, staying only slightly above ($0.01\text{--}0.03$) at $k_B T \sim 4|m_5|$. If instead each channel is normalized to its own base-$T$ value (inset), the curves start at $(1, 1)$ and deviate by at most $\sim 0.04$ above $F$. The thermal separation between optical and static channels thus remains prominent in 3D, whereas diagnosing the bulk offset $-\epsilon/\pi$ itself calls for \emph{absolute} $e^2/(2h)$ calibration or the low-$T$ gate sign reversal~\eqref{eq:bulk_sign_reversal}.

\subsection{Thin-Film Transfer-Matrix Optics}
\label{sec:transfer_matrix_optics}

For normal incidence across vacuum, top conducting sheet, TI slab (thickness $d_{\mathrm{TI}}$, refractive index $n_{\mathrm{TI}} = \sqrt{\varepsilon_{\mathrm{TI}}}$, phase $\delta = k_0 n_{\mathrm{TI}} d_{\mathrm{TI}}$, $k_0 = \omega/c$), bottom sheet, and substrate ($n_s$), the circular-polarization ($E_\pm = E_x \pm \ii E_y$) transfer matrix reads (Appendix~\ref{app:transfer_matrix})
\begin{align}
M_\pm &=
\begin{pmatrix} 1 & 0 \\ y_{t,\pm} & 1 \end{pmatrix}
\begin{pmatrix} \cos\delta & -\ii n_{\mathrm{TI}}^{-1}\sin\delta \\ -\ii n_{\mathrm{TI}}\sin\delta & \cos\delta \end{pmatrix}
\begin{pmatrix} 1 & 0 \\ y_{b,\pm} & 1 \end{pmatrix},
\label{eq:transfer_matrix_slab}\\
y_{j,\pm} &= Z_0\bigl(\sigma_{xx}^j \mp \ii\,\sigma_{xy}^j\bigr),
\label{eq:transfer_matrix_y}
\end{align}
where $Z_0 \approx 377\,\Omega$ is the free-space impedance. Defining $A_\pm$ and $B_\pm$ as substrate-matched elements yields the transmission and reflection amplitudes $t_\pm, r_\pm$ and rotation/ellipticity angles ($\theta_K, \eta_K$ follow from $t_\pm \to r_\pm$):
\begin{align}
A_\pm &= (M_\pm)_{11} + n_s(M_\pm)_{12},
\label{eq:A_pm_def}\\
B_\pm &= (M_\pm)_{21} + n_s(M_\pm)_{22},
\label{eq:B_pm_def}\\
t_\pm &= \frac{2}{A_\pm + B_\pm},
\label{eq:t_AB_def}\\
r_\pm &= \frac{A_\pm - B_\pm}{A_\pm + B_\pm},
\label{eq:r_AB_def}\\
\theta_F &= \frac{1}{2}\arg\!\left(\frac{t_+}{t_-}\right),
\label{eq:thetaF_def}\\
\eta_F &= -\frac{1}{2}\ln\left|\frac{t_+}{t_-}\right|.
\label{eq:etaF_def}
\end{align}

In the sub-wavelength regime ($\delta \ll 1$, relevant at sub-THz frequencies around $100\,\mathrm{GHz}$), parallel and antiparallel films behave qualitatively differently (Fig.~\ref{fig:dual_channel_signals}(b)). In a \textbf{parallel QAH film} ($\sigma_{xy}^t = \sigma_{xy}^b$), both surfaces add coherently; to first order in Hall conductivity,
\begin{align}
\theta_F(T)+\ii\eta_F(T) &\;\simeq\; \frac{2\alpha R_{\opt}^{\mathrm{2D}}(T)}{1+n_s+Z_0(\sigma_{xx}^t+\sigma_{xx}^b)},
\label{eq:qah_fk_thin}\\
\theta_K(T) &\;\simeq\; -\frac{4\alpha}{n_s^2 - 1}\,\re R_{\opt}^{\mathrm{2D}}(T),
\label{eq:qah_kerr_thin}
\end{align}
The longitudinal conductivities include thermally excited Drude carriers and generate ellipticity; the Kerr approximation assumes negligible longitudinal loading, giving milliradian rotations ($|\theta_F(0)| \approx 3.5\,\mathrm{mrad}$ for $n_s = 3.2$) well within reach of time-domain THz spectroscopy \cite{Okada2016,WuArmitage2016}. In an \textbf{antiparallel axion-insulator film} ($\sigma_{xy}^t = -\sigma_{xy}^b$), by contrast, the leading $\mathcal{O}(\delta^0)$ terms cancel identically \cite{MorimotoFurusakiNagaosa2015}: for lossless media, ellipticities scale linearly ($\propto k_0 d_{\mathrm{TI}}$) and Kerr/Faraday rotations vanish quadratically ($\propto (k_0 d_{\mathrm{TI}})^2$). For nanometer-scale films ($d_{\mathrm{TI}} \sim 10\text{--}50\,\mathrm{nm}$), $|\theta_K|$ falls below $10^{-5}\,\mathrm{mrad}$, with thick slabs ($d_{\mathrm{TI}} \gtrsim 20\text{--}50\,\mu\mathrm{m}$) approaching the semi-infinite reflection limit only when back-interface reflection is suppressed or resolved
\begin{equation}
\left|\theta_K^{\mathrm{single}}(0)\right| = \frac{2\alpha}{\varepsilon_{\mathrm{TI}} - 1} \approx 0.30\,\mathrm{mrad}
\label{eq:kerr_single_surface}
\end{equation}
(for $\varepsilon_{\mathrm{TI}} = 50$). Thin-film optical readout therefore favors parallel QAH layers, single-surface semi-magnetic structures \cite{Mogi2022} (where $\theta_F$ is halved), field-aligned reference states, or resonant cavities, while single-interface Kerr reflection also requires control of the back interface.

\section{Surface-Localized Caps vs.\ Uniform Bulk Pseudoscalar Mass}
\label{sec:proximity}

The uniform-bulk formulas~\eqref{eq:theta_eff_mu_sw}--\eqref{eq:theta_eff_mu_mats} assume a spatially constant pseudoscalar mass $m_5$, whereas many heterostructures---such as ferromagnetic proximity bilayers and modulation-doped sandwiches with magnetic cap thickness $d_m \sim 1\text{--}5\,\mathrm{nm}$ \cite{Mogi2017,Xiao2018,Mogi2022}---confine magnetism near the boundary. Importantly, opening a surface exchange gap does \emph{not} by itself generate a bulk pseudoscalar mass $m_5\,\ii\beta\gamma^5$: uniform ferromagnetic exchange preserves spatial inversion $\mathcal{P}$ and couples to a distinct Dirac bilinear with different consequences for the bulk axion angle \cite{LiWangQiZhang2010}. The step profile analyzed below therefore describes an idealized finite-thickness $\mathcal{P},\mathcal{T}$-broken (axion-active) cap; linking any specific ferromagnetic or doped cap to a nonzero $m_5^0$ requires microscopic justification beyond this continuum model.

\subsection{Step-Profile Lowest-Landau-Level Bound State}
\label{sec:step_profile_model}

Because the unitary symmetries $\mathcal{U}$ and $\mathcal{W}$ of Eqs.~\eqref{eq:U_def}--\eqref{eq:W_def} act point-by-point in depth, all higher Landau levels ($N \ge 1$) continue to cancel identically from the $\theta$-odd channel for any profile $m_5(r)$. Starting from the $N = 0$ Hamiltonian~\eqref{eq:H_LLL_def} and boundary condition~\eqref{eq:H_LLL_bc} on $r = -z \ge 0$ (setting $\hbar$ and $v_F$ to unity), consider a uniform topological scalar mass $m_4 = -M_4 < 0$ and a piecewise-constant cap of thickness $d_m > 0$:
\begin{align}
m_5(r) &= \begin{cases}
m_5^0, & 0 \le r < d_m \quad (\text{Region I: }\theta = \pi - \epsilon),\\[0.25em]
0, & r > d_m \quad (\text{Region II: }\theta = \pi),
\end{cases}
\label{eq:m5_step_def}\\
\epsilon &\equiv \arctan\!\left(\frac{m_5^0}{M_4}\right),
\label{eq:m5_step_eps}
\end{align}
with $|m|$ the Region~I mass modulus.

Matching decaying eigenspinors across $r = d_m$ (Appendix~\ref{app:step_profile_deriv}, with real decay constants $q_1, q_2$ in Regions~I and~II) gives the exact bound-state condition for $E_b(d_m) \in (-M_4, 0)$ (taking $m_5^0 > 0$):
\begin{equation}
q_1\bigl(q_2 + E - M_4\bigr)
+ \tanh(q_1 d_m)\Bigl[(M_4 - E)(M_4 + E + m_5^0) + q_2\bigl(m_5^0 + E - M_4\bigr)\Bigr] = 0.
\label{eq:Eb_step_exact}
\end{equation}
For weak exchange ($|m_5^0| \ll M_4$), first-order perturbation theory on the unperturbed surface zero mode $\chi_0 \propto \ee^{-M_4 r}$ gives compact expressions for the step cap and for an exponential proximity tail of decay length $\lambda_m$:
\begin{align}
E_b(d_m) &= -m_5^0 \left(1 - \ee^{-2 M_4 d_m / (\hbar v_F)}\right) + \mathcal{O}\!\left(\frac{(m_5^0)^3}{M_4^2}\right),
\label{eq:Eb_step_pert}\\
E_b^{\mathrm{exp}}(\lambda_m) &\;\simeq\; -m_5^0\,\frac{2 M_4 \lambda_m / (\hbar v_F)}{1 + 2 M_4 \lambda_m / (\hbar v_F)}.
\label{eq:Eb_exp_pert}
\end{align}
Even at $\theta = 0.85\pi$, Eq.~\eqref{eq:Eb_step_pert} tracks the exact root of Eq.~\eqref{eq:Eb_step_exact} within $2\%$ for all thicknesses, saturating toward $-m_5^0$ over the bulk penetration scale $\xi_0 = \hbar v_F/(2 M_4)$.

\subsection{Buried Domain-Wall Charge and Capacitive Dipole Weight}
\label{sec:buried_wall}

Using the overflow-free transfer-matrix Matsubara Green's function $G(r, r'; \ii\omega_n)$ of Appendix~\ref{app:step_profile_deriv}, the depth-resolved neutral Hall charge density per flux quantum is
\begin{align}
\rho(r, T; d_m) &= -4 k_B T \sum_{n=0}^{\infty} \re\Tr G(r, r; \ii\omega_n),
\label{eq:rho_step_def}\\
\int_0^\infty \rho(r, T; d_m)\,\dd r &= \frac{\theta_{\eff}^{\mathrm{tot}}(T; d_m)}{\pi}.
\label{eq:rho_step_norm}
\end{align}
In the thick-cap limit, integrating around the outer boundary recovers the uniform-bulk result~\eqref{eq:theta_eff_mu_mats}.

Integrating over the full half-space captures Callan--Harvey anomaly inflow \cite{CallanHarvey1985} at both jumps of $\theta(r)$. At $T = 0$, for well-separated interfaces, the outer vacuum interface ($r = 0$, jump $0 \to \pi - \epsilon$) and the fully gapped internal interface ($r = d_m$, jump $\pi - \epsilon \to \pi$, hosting no gapless mode) carry complementary fractional charges. Their total remains one half for every $d_m>0$, although separate sheet charges require resolved interfaces:
\begin{align}
\frac{Q_{\mathrm{outer}}(0)}{e\,(\delta\Phi/\Phi_0)} &= \frac{1}{2} - \frac{\epsilon}{2\pi},
\label{eq:Q_outer_wall}\\
\frac{Q_{\mathrm{wall}}(0)}{e\,(\delta\Phi/\Phi_0)} &= +\frac{\epsilon}{2\pi},
\label{eq:Q_buried_wall}\\
\frac{Q_{\mathrm{tot}}(0; d_m)}{e\,(\delta\Phi/\Phi_0)} &= +\frac{1}{2}\,\sgn(m_5^0).
\label{eq:Q_tot_sum_rule}
\end{align}

\begin{figure}[t]
\centering
\includegraphics[width=0.88\textwidth]{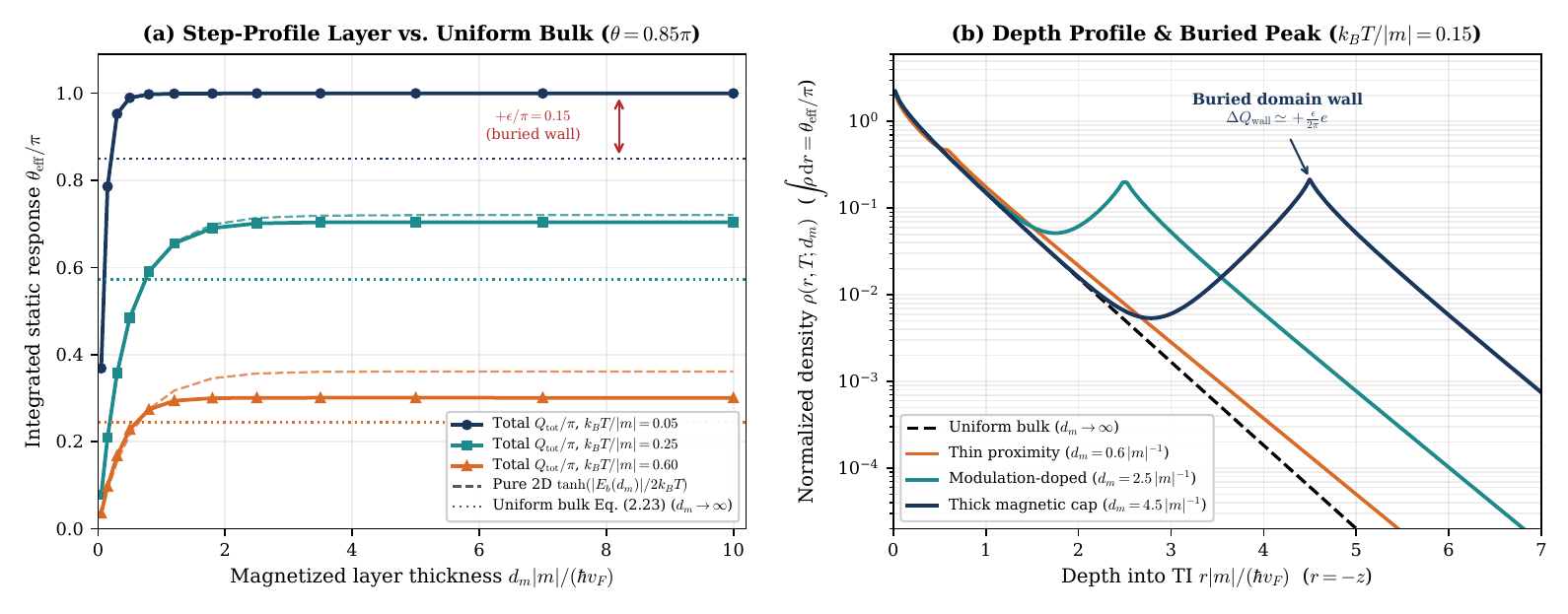}
\caption{\textbf{Step-profile cap vs.\ uniform bulk mass ($\theta = 0.85\pi$, $\epsilon = 0.15\pi$).} (a) Total response $\theta_{\eff}^{\mathrm{tot}}/\pi$ from Eq.~\eqref{eq:rho_step_def} versus $d_m|m|/(\hbar v_F)$ (solid), compared with the pure 2D law $\tanh(|E_b(d_m)|/2 k_B T)$ (dashed) and uniform bulk Eq.~\eqref{eq:theta_eff_mu_mats} at neutrality (dotted). (b) Spatial charge density $\rho(r, T; d_m)$ at $k_B T/|m| = 0.15$, displaying the buried Callan--Harvey peak Eq.~\eqref{eq:Q_buried_wall} at $r = d_m$.}
\label{fig:proximity_vs_bulk}
\end{figure}

Figure~\ref{fig:proximity_vs_bulk} implies two direct physical consequences. First, for well-separated interfaces and $k_BT\ll|m|$, the buried charge has weak thermal corrections while the outer response depends on $E_b(d_m)$. Overlapping profiles require the full resolvent. The neutral static smooth-bulk susceptibility used in Section~\ref{sec:axion_polaritons} is
\begin{equation}
\begin{gathered}
G=2y^2\sum_{n=0}^{\infty}\bigl[(2n+1)^2+y^2\bigr]^{-3/2},
\qquad y=\frac{|m|}{\pi k_BT},\\[0.3em]
G\to1\quad(k_BT\ll|m|),\qquad
G\simeq\frac{7\zeta(3)}{4\pi^2}\left(\frac{|m|}{k_BT}\right)^2
\quad(k_BT\gg|m|).
\end{gathered}
\label{eq:G_bulk_susceptibility}
\end{equation}
It applies to a spatially broad wall rather than replacing the sharp-step calculation.

Second, in a floating slab of thickness $d_{\mathrm{TI}}$ with symmetric top and bottom caps ($d_m\gg\xi_0$ and $d_{\mathrm{TI}}-2d_m\gg\xi_0$), the linear potential drop across the slab weights each buried sheet at $r = d_m$ by $(1 - 2 d_m/d_{\mathrm{TI}})$ relative to its outer sheet in the antisymmetric differential channel:
\begin{align}
\frac{\Delta Q_{\eff}(0)}{e\,(\delta\Phi/\Phi_0)} &= \frac{1}{2} - \frac{\epsilon}{\pi}\,\frac{d_m}{d_{\mathrm{TI}}},
\label{eq:buried_dipole_weight}\\
\Delta Q_{\mathrm{diff}} &= 2 S_{\ax}(0)\,\Delta Q_{\eff},
\label{eq:buried_dipole_diff}
\end{align}
where $S_{\ax}$ is the floating electrostatic transfer factor given in Eq.~\eqref{eq:S_ax_def}. The formal variation is $\epsilon/(2\pi)$, about $0.0048$ for $\epsilon=0.03$. The endpoints are $1/2$ for a thin cap and $\theta/(2\pi)$ for uniform bulk; overlapping sheets near either endpoint require the full profile. Measuring a series of matched slabs with varying $d_m/d_{\mathrm{TI}}$ offers a direct conceptual test of the buried Callan--Harvey charge $+\epsilon/(2\pi)$, provided the caps microscopically realize a bulk pseudoscalar mass $m_5^0$.

\section{Conceptual Observables: Symmetry Projection and Electrostatic Screening}
\label{sec:electrostatics}

To connect the intrinsic fixed-$\mu$ St\v{r}eda relation~\eqref{eq:flux_charge_basic} to macroscopic observables in gated slabs, three elementary theoretical ingredients are needed: projecting out the $\theta$-odd sector via magnetic order-parameter reversal, accounting for self-consistent electrostatic screening by compressible Dirac surface states, and verifying that a slowly varying magnetic field remains inside the equilibrium static limit. Detailed instrumentation, fabrication, and noise engineering lie outside our theoretical scope; we restrict ourselves here to the ideal linear-response relations and illustrative order-of-magnitude scales (with simplified reference tables in Appendix~\ref{app:exp_tables}).

\subsection{Symmetry Projection Under Order-Parameter Reversal}
\label{sec:M_meaning}

At any finite perpendicular magnetic field, the $\theta$-odd static response is isolated by comparing two time-reversed magnetic states labeled $+\mathbf{M}$ and $-\mathbf{M}$:
\begin{equation}
\sigma_{xy}^{\stat,\mathrm{odd}}(T, \mu)
\equiv \frac{1}{2}\Bigl[
  \sigma_{xy}^{\stat}(+\mathbf{M}; T, \mu)
  - \sigma_{xy}^{\stat}(-\mathbf{M}; T, \mu)
\Bigr].
\label{eq:M_antisym_mu}
\end{equation}
The physical identity of $\mathbf{M}$ depends on the magnetic symmetry of the crystal (Table~\ref{tab:M_platforms} of Appendix~\ref{app:exp_tables}): in uniformly magnetized QAH, semi-magnetic, or odd-layer $\mathrm{MnBi}_2\mathrm{Te}_4$ films, $\mathbf{M}$ is the out-of-plane remanent magnetization; in antiparallel dual-cap sandwiches \cite{Mogi2017,Xiao2018}, it represents the globally inverted cap pair $(\mathbf{M}_t, -\mathbf{M}_b)$; and in intrinsic even-layer antiferromagnets \cite{Otrokov2019,Liu2020,ZhangMn2Bi2Te5_2020}, it represents the staggered N\'eel vector $\mathbf{n}$ (which exchanges time-reversed domains). Throughout, boldface $\mathbf{M}$ denotes this magnetic order parameter, distinct from the italic scalar bulk mass parameter $M$ in lattice Dirac models \cite{CompanionV5}.

In the smooth weak-field regime, under a harmonic field $B(t) = B_0\sin(\Omega t)$, the time-reversal-even density $n_{\surf}^{\mathrm{even}}$ begins at $\mathcal{O}(B^2)$ and therefore oscillates at even harmonics ($2\Omega, 4\Omega, \dots$), while any residual static field $B_{\mathrm{dc}}$ mixes a $\mathcal{T}$-even term into the fundamental harmonic $\Omega$. Subtracting the two reversed states~\eqref{eq:M_antisym_mu} eliminates all $\mathcal{T}$-even contributions---higher Landau levels, orbital diamagnetism, and non-magnetic inductive backgrounds---provided that $+\mathbf{M}$ and $-\mathbf{M}$ genuinely realize $m_5 \to -m_5$ with all other band and electrostatic parameters unchanged. As a point of principle, however, a surviving $\mathbf{M}$-odd signal is a \emph{necessary symmetry filter} rather than unique proof of axion electrodynamics, since non-topological $\mathcal{T}$-breaking responses also change sign under $\mathbf{M} \to -\mathbf{M}$. Confirming emergent axion behavior therefore requires combining Eq.~\eqref{eq:M_antisym_mu} with the quantitative scaling and sign-reversal predictions of Sections~\ref{sec:regimes_T0} and~\ref{sec:optical_disorder}.

\subsection{Quantum Capacitance and Ideal Electrostatic Transfer Factors}
\label{sec:multigate_models}

The St\v{r}eda derivative~\eqref{eq:streda_def} is defined at fixed chemical potential $\mu$, whereas in a finite capacitor geometry an induced surface charge shifts the local electrostatic potential $\phi$ and hence the local chemical potential $\mu = \tilde{\mu} + e\phi$ relative to the equilibrated electrochemical potential $\tilde{\mu}$. By Gauss's law, excited carriers on each $(2+1)$-dimensional Dirac surface provide an internal screening capacitance per unit area---the thermodynamic quantum capacitance---given by
\begin{equation}
\begin{aligned}
c_q^{(1)}(T, \mu) &\equiv e^2 \left.\frac{\partial n_{\surf}}{\partial\mu}\right|_{T} \\[0.25em]
&= \frac{e^2 k_B T}{2\pi(\hbar v_F)^2}\int_{|m_5|/(2 k_B T)}^{\infty} y\,\dd y
\left[\operatorname{sech}^2\!\left(y - \frac{\mu}{2 k_B T}\right) + \operatorname{sech}^2\!\left(y + \frac{\mu}{2 k_B T}\right)\right].
\end{aligned}
\label{eq:cq_general_mu}
\end{equation}
At neutrality ($\mu = 0$, $u \equiv |m_5|/(2 k_B T)$), this evaluates in closed form to
\begin{equation}
c_q^{(1)}(T, 0) = \frac{e^2 k_B T}{\pi(\hbar v_F)^2}\bigl[\ln(2\cosh u) - u\tanh u\bigr],
\label{eq:cq_mu0}
\end{equation}
vanishing exponentially inside the gap ($k_B T \ll |m_5|$) and reducing to the linear thermal and zero-temperature metallic asymptotics
\begin{align}
c_q^{(1)}(T, 0) &\;\simeq\; \frac{e^2 k_B T \ln 2}{\pi(\hbar v_F)^2} && (k_B T \gg |m_5|),
\label{eq:cq_asymptotics_T}\\
c_q^{(1)}(0, \mu) &= \frac{e^2|\mu|}{2\pi(\hbar v_F)^2} && (|\mu| > |m_5|).
\label{eq:cq_asymptotics}
\end{align}

\begin{figure}[t]
\centering
\includegraphics[width=0.87\textwidth]{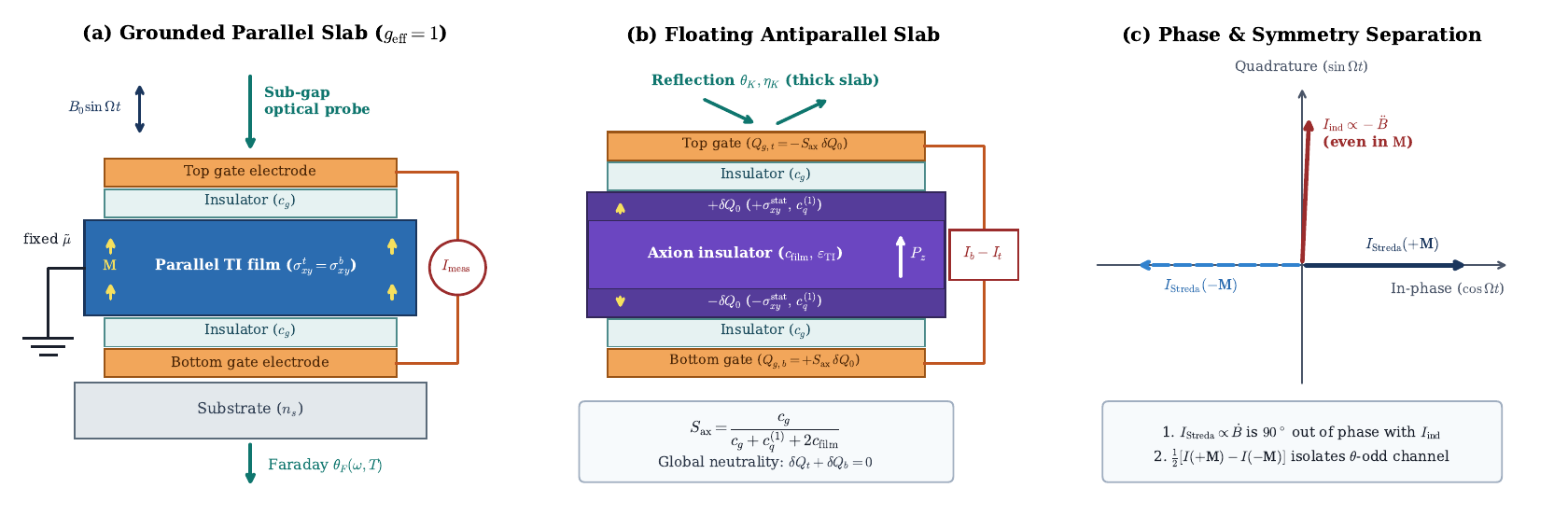}
\caption{\textbf{Conceptual dual-channel geometries and phase separation.} (a) Grounded symmetric dual-gate parallel slab ($g_{\eff} = 1$) coupled to a reservoir fixing $\tilde{\mu}$, probed simultaneously by a slow field modulation $B_0\sin(\Omega t)$ and sub-gap Faraday transmission $\theta_F(\omega, T)$. (b) Electrically floating antiparallel slab showing opposing surface charges $\pm\delta Q_0$ and differential gate readout $I_b - I_t$. (c) Harmonic phase relation between the in-phase St\v{r}eda charging current ($I_{\mathrm{Streda}} \propto \cos\Omega t$, odd in $\mathbf{M}$, Eq.~\eqref{eq:I_streda_inphase}) and nonmagnetic circuit-loop pickup ($I_{\mathrm{ind}} \propto \sin\Omega t$, even in $\mathbf{M}$, Eq.~\eqref{eq:I_ind_quad}).}
\label{fig:device_schematic}
\end{figure}

Consider an idealized slab of area $A = L^2$ driven by $B(t) = B_0\sin(\Omega t)$ ($f = \Omega/(2\pi)$) and separated from external conducting gates by insulating layers of geometric capacitance per unit area $c_g = \varepsilon_0\varepsilon_{\mathrm{ox}}/d_{\mathrm{ox}}$ ($C_g = A c_g$). The amplitude of the induced displacement current flowing to the gates factorizes into the ideal scale $I_0$ of two adding QAH surfaces, the intrinsic static ratio $R_{\stat}$, and a dimensionless electrostatic divider factor $S_{\mathrm{arch}} \in (0, 1]$:
\begin{align}
I_0 &\equiv \Omega A\,\frac{e^2}{h}\,B_0,
\label{eq:I0_def}\\
I_{\mathrm{meas}}(T, \mu) &= I_0\,R_{\stat}(T, \mu)\,S_{\mathrm{arch}}(T, \mu).
\label{eq:I_meas_factorized}
\end{align}
Equivalent opposite faces of a uniform bulk mass instead cancel in the summed signal at matched chemical potentials; their intrinsic coefficients require a resolved-face or differential readout. A single gate reads both source charges through Eq.~\eqref{eq:app_top_gate_weight}; they are unequal when only one face is in Regime~II. The $2\times 2$ model of Appendix~\ref{app:electrostatic_matrix} gives three simple limits (illustrated conceptually in Fig.~\ref{fig:device_schematic}):
\begin{enumerate}
\item \textbf{Grounded single-gate parallel slab ($g_{\eff} = 2$):} When an ultrathin parallel-magnetized film is connected to a grounded particle reservoir ($\delta\tilde{\mu} = 0$) with one gate electrode, both surfaces share a common potential shift and screen in parallel:
\begin{equation}
S_{\mathrm{gate}}^{(g=2)}(T, \mu) = \frac{c_g}{c_g + 2 c_q^{(1)}} = 1 - \frac{C_{\mathrm{tot}}^{(g=2)}}{C_g}.
\label{eq:S_gate_g2}
\end{equation}
\item \textbf{Grounded symmetric dual-gate parallel slab ($g_{\eff} = 1$, Fig.~\ref{fig:device_schematic}(a)):} Identical top and bottom gates halve the relative quantum-capacitance loading while collecting the full two-surface charge:
\begin{equation}
S_{\mathrm{gate}}^{(g=1)}(T, \mu) = \frac{c_g}{c_g + c_q^{(1)}} = 1 - \frac{C_{\mathrm{tot}}^{(g=1)}}{2 C_g}.
\label{eq:S_gate_g1}
\end{equation}
Equivalently, adjusting the gate potential to maintain $\delta\phi = 0$ (active compensation \cite{LiEtAl2026}) holds $\mu$ strictly fixed and eliminates the $c_q^{(1)}$ suppression altogether.
\item \textbf{Floating symmetric dual-gate antiparallel slab (Fig.~\ref{fig:device_schematic}(b)):} In an electrically isolated antiparallel slab with internal dielectric capacitance per unit area
\begin{equation}
c_{\mathrm{film}} = \frac{\varepsilon_0\varepsilon_{\mathrm{TI}}}{d_{\mathrm{TI}}},
\label{eq:c_film_def}
\end{equation}
symmetry and global neutrality give opposite potential shifts on the two surfaces ($\delta\phi_b = -\delta\phi_t$), recovering the open-circuit magnetoelectric depolarizing field as $c_g, c_q \to 0$ \cite{WangLianQiZhang2015,LeiMahonCanaliMacDonald2024}. The differential image current $I_{\mathrm{diff}}$ between the bottom and top gates obeys Eq.~\eqref{eq:I_meas_factorized} with
\begin{equation}
S_{\ax}(T, \mu) = \frac{c_g}{c_g + c_q^{(1)} + 2 c_{\mathrm{film}}}.
\label{eq:S_ax_def}
\end{equation}
Above the bulk gap ($k_B T \gtrsim |m|$), thermally activated bulk carriers introduce 3D Debye screening ($\kappa_D \equiv 1/\lambda_D^{\mathrm{3D}}$, Section~\ref{sec:complementary_bounds}), replacing
\begin{equation}
2 c_{\mathrm{film}} \;\longrightarrow\; c_{\mathrm{film}}\,\kappa_D d_{\mathrm{TI}}\coth\!\left(\frac{\kappa_D d_{\mathrm{TI}}}{2}\right),
\label{eq:cfilm_debye_replace}
\end{equation}
which suppresses the transfer factor once $d_{\mathrm{TI}} \gg \lambda_D^{\mathrm{3D}}$.
\end{enumerate}
The second equalities in Eqs.~\eqref{eq:S_gate_g2}--\eqref{eq:S_gate_g1} are useful theoretically because they express $S_{\mathrm{gate}}$ directly in terms of the total thermodynamic gate-to-film capacitance $C_{\mathrm{tot}}(T, \mu)$, without requiring prior knowledge of $v_F$ or $|m_5|$.

To convey the typical physical scales (illustrated in Fig.~\ref{fig:dual_channel_signals} and Table~\ref{tab:dual_channel_signals} of Appendix~\ref{app:exp_tables}), taking illustrative literature parameters---a $(100\,\mu\mathrm{m})^2$ film, $B_0 = 1\,\mathrm{mT}$, $f = 300\,\mathrm{Hz}$, $v_F = 5\times 10^5\,\mathrm{m/s}$, substrate index $n_s = 3.2$, and surface half-gap $|m_5| = 1\text{--}3\,\mathrm{meV}$---gives a two-surface QAH current scale $I_0 \sim 0.7\,\mathrm{pA}$ and parallel-film Faraday rotation $\theta_F(0) \sim 3.5\,\mathrm{mrad}$. Across temperatures where $k_B T \sim |m_5|$, the ratio $R_{\homog}/R_{\stat}$ grows to $\sim 1.5\text{--}2.1$, with illustrative gate currents of order $0.1\text{--}0.7\,\mathrm{pA}$ (scaling linearly with sample area $A$) and optical rotations of a few milliradians. In floating antiparallel slabs, $S_{\ax}$ increases with slab thickness $d_{\mathrm{TI}}$ and gate permittivity $\varepsilon_{\mathrm{ox}}$, as shown in the inset of Fig.~\ref{fig:dual_channel_signals}(b).

\begin{figure}[t]
\centering
\includegraphics[width=0.84\textwidth]{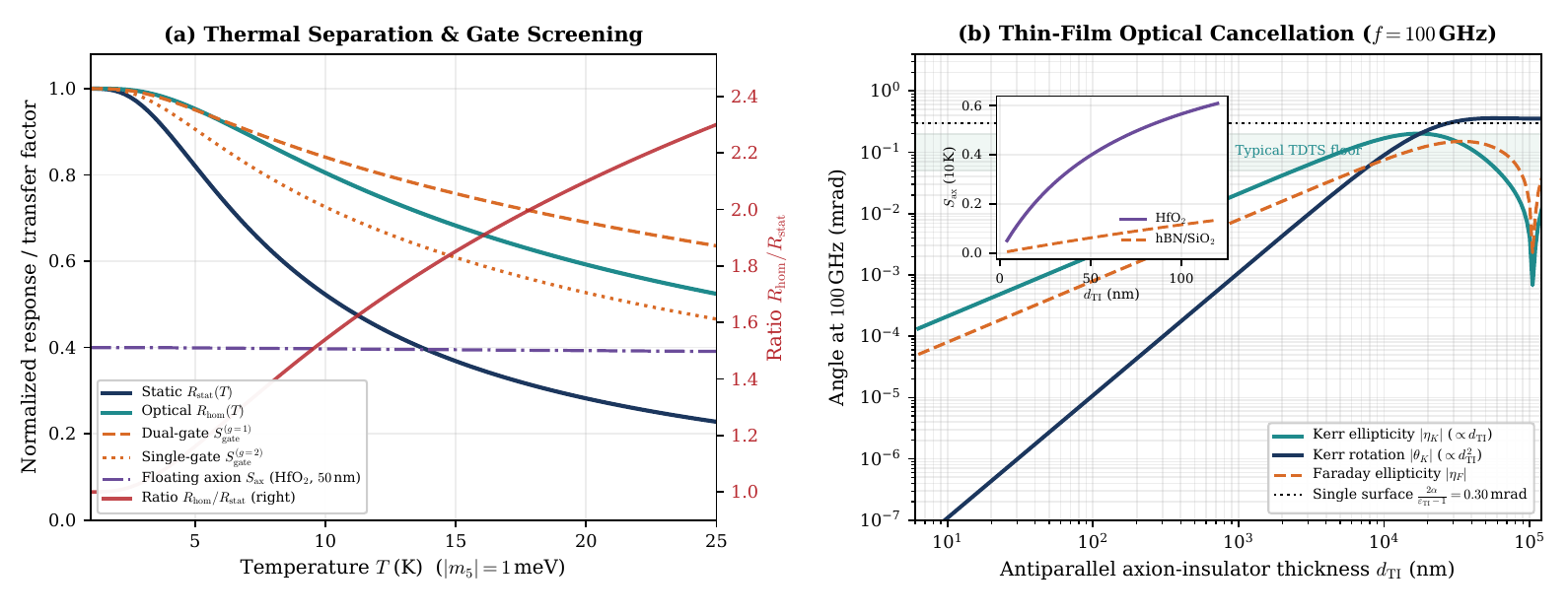}
\caption{\textbf{Thermal channel separation, electrostatic transfer factors, and thin-film optical cancellation.} (a) Normalized static and homogeneous ratios $R_{\stat}$, $R_{\homog}$, their ratio (right axis), and representative transfer factors $S_{\mathrm{gate}}^{(g=1,2)}$, $S_{\ax}$ versus $T$ at $|m_5| = 1\,\mathrm{meV}$ (Table~\ref{tab:dual_channel_signals}). (b) Antiparallel transfer-matrix amplitudes at $100\,\mathrm{GHz}$ versus slab thickness $d_{\mathrm{TI}}$ ($\varepsilon_{\mathrm{TI}} = 50$, $n_s = 3.2$). \emph{Inset:} $S_{\ax}(10\,\mathrm{K})$ versus $d_{\mathrm{TI}}$ contrasting representative high- and moderate-permittivity gate insulators ($\varepsilon_{\mathrm{ox}} = 20$ solid, $\varepsilon_{\mathrm{ox}} = 4$ dashed).}
\label{fig:dual_channel_signals}
\end{figure}

\subsection{Equilibrium Frequency Condition and Faraday Induction}
\label{sec:noise_budget}

In linear response, realizing the static thermodynamic limit ($\omega = 0$ taken before $\mathbf{q} \to \mathbf{0}$) requires the modulation frequency $f$ to sit well below the lateral 2D diffusive relaxation rate across the sample of size $L$ (Appendix~\ref{app:electrostatic_matrix}):
\begin{align}
f_{\mathrm{eq}}(T) &= \frac{\pi\,\sigma_{xx}(T)}{c_{\eff}(T)\,L^2},
\label{eq:f_eq_diffusion}\\
c_{\eff}(T) &= \left[c_g^{-1}+c_q(T)^{-1}\right]^{-1}.
\label{eq:ceff_def}
\end{align}
When $f\ll f_{\mathrm{eq}}(T)$, carriers redistribute fast enough to keep $\tilde\mu$ spatially uniform. At faster drive, Faraday-induced Hall currents can still deliver charge, with a transport coefficient that need not lie below the static value. Extrinsic terms make the difference model-dependent. A frequency sweep establishing the low-frequency limit is therefore needed; linear current versus frequency alone does not establish equilibrium.

From Faraday's law, a time-varying magnetic field also induces an ordinary electromotive force $\mathcal{E}_{\mathrm{ind}} = -A_{\mathrm{loop}}\dot{B}$ in any surrounding circuit loop of area $A_{\mathrm{loop}}$. In the quasi-static capacitive regime ($\Omega R C_{\mathrm{tot}} \ll 1$), the resulting displacement current and the topological St\v{r}eda current exhibit distinct harmonic phases:
\begin{align}
I_{\mathrm{ind}}(t) &\;\approx\; -C_{\mathrm{tot}} A_{\mathrm{loop}}\,\ddot{B}(t) \;\propto\; \sin(\Omega t),
\label{eq:I_ind_quad}\\
I_{\mathrm{Streda}}(t) &\;\propto\; \dot{B}(t) \;\propto\; \cos(\Omega t).
\label{eq:I_streda_inphase}
\end{align}
This nonmagnetic circuit pickup is $90^\circ$ out of phase with the St\v{r}eda current (Fig.~\ref{fig:device_schematic}(c)) and even under $\mathbf M\to-\mathbf M$. The sample's Faraday-driven Hall current can instead share the magnetic parity and phase of static charging; these filters alone do not separate the two.

\section{Dynamical Axion Response and Complementary Observables}
\label{sec:dynamical_axion}

In antiferromagnetic topological insulators breaking both $\mathcal{P}$ and $\mathcal{T}$, longitudinal N\'eel-vector fluctuations modulate $m_5$ and give rise to a dynamical axion field $\delta\theta(t, \mathbf{x})$ \cite{LiWangQiZhang2010,ZhangMn2Bi2Te5_2020,Nenno2020,SekineNomura2021}, recently investigated optically in even-layer $\mathrm{MnBi}_2\mathrm{Te}_4$ \cite{QiuEtAl2025}. Below we analyze thermal effects on the static axion susceptibility and bulk axion polaritons, followed by brief theoretical remarks on dark-matter axion media \cite{Marsh2019,SchuetteEngel2021} and four complementary probes.

\subsection{Static Axion Susceptibility and Harmonic Generation}
\label{sec:axion_susceptibility}

For a slow, quasi-static variation $\theta(t) = \theta_0 + \delta\theta(t)$ at charge neutrality and fixed mass modulus, expanding Eq.~\eqref{eq:theta_eff_mu_mats} at $\mu = 0$ defines the finite-temperature static axion susceptibility
\begin{align}
\theta_{\eff}^{\stat}(\theta_0 + \delta\theta, T)
&= \theta_{\eff}^{\stat}(\theta_0, T) + \chi_\theta(\theta_0, T)\,\delta\theta
+ \frac{1}{2}\,\chi_\theta'(\theta_0, T)\,(\delta\theta)^2 + \mathcal{O}\bigl((\delta\theta)^3\bigr),
\label{eq:theta_taylor_dyn}\\
\chi_\theta(\theta_0, T)
&\equiv \frac{\partial\theta_{\eff}^{\stat}}{\partial\theta_0}
= 2 x \sum_{n=0}^{\infty}\left[\frac{\cos\theta_0}{D_n} + \frac{x\sin^2\theta_0\,r_n}{D_n^2}\right],
\label{eq:chi_theta_exact}
\end{align}
with Matsubara shorthand
\begin{align}
r_n &\equiv \sqrt{(2n+1)^2 + x^2},
\label{eq:chi_theta_rn}\\
D_n &\equiv r_n^2 + x\cos\theta_0\,r_n.
\label{eq:chi_theta_aux}
\end{align}
The perturbation must change the mass phase; generic magnetic softening also changes its modulus. Strain or a driven order parameter is a possible source only if its microscopic couplings implement the assumed phase variation at fixed modulus. In a constant perpendicular field $B_z$, a harmonic modulation of amplitude $\delta\theta_0$ and frequency $\omega_d$ induces an oscillating surface charge even at fixed $B_z$:
\begin{equation}
\begin{aligned}
\delta Q_{\surf}(t) &= \frac{e^2}{2\pi h}\,A B_z\,\chi_\theta(\theta_0, T)\,\delta\theta_0\sin(\omega_d t) \\[0.25em]
&\quad + \frac{e^2}{8\pi h}\,A B_z\,\chi_\theta'(\theta_0, T)\,(\delta\theta_0)^2\bigl[1 - \cos(2\omega_d t)\bigr] + \cdots.
\end{aligned}
\label{eq:harmonic_gen_axion}
\end{equation}

\begin{figure}[t]
\centering
\includegraphics[width=0.88\textwidth]{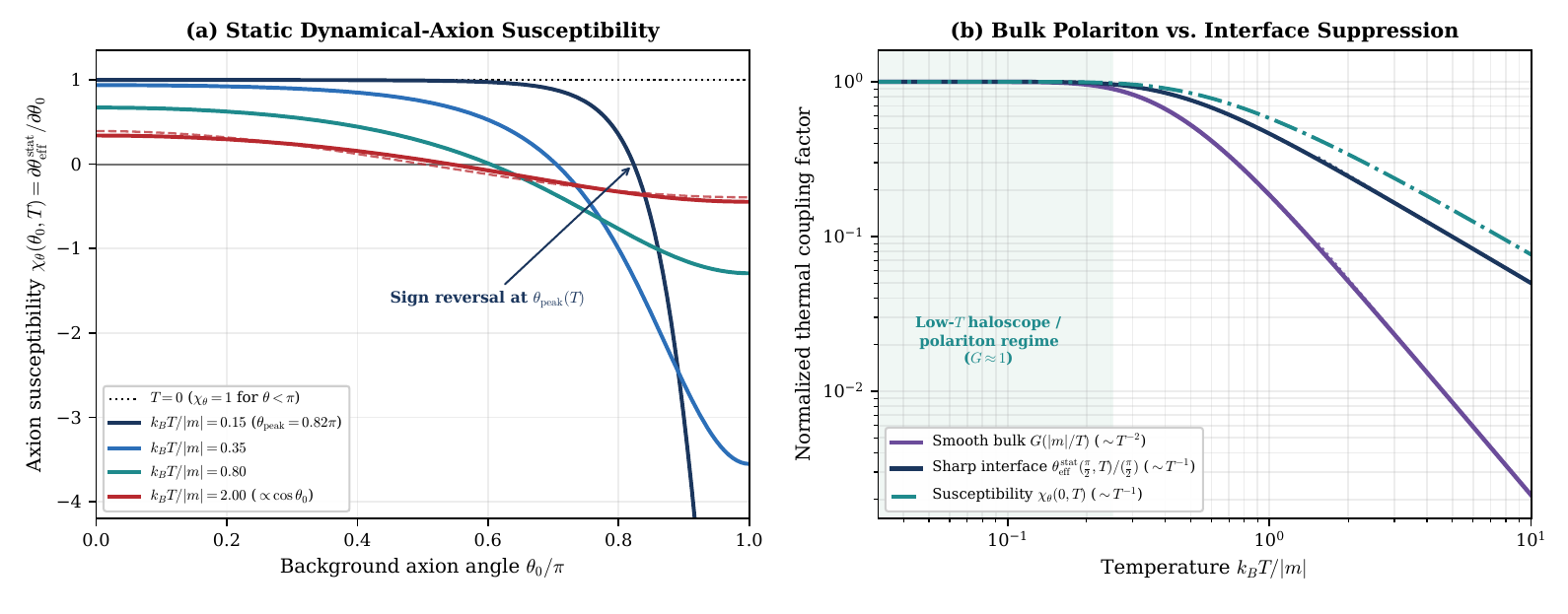}
\caption{\textbf{Static axion susceptibility and bulk-vs.-interface thermal suppression.} (a) $\chi_\theta(\theta_0, T)$ from Eq.~\eqref{eq:chi_theta_exact} versus $\theta_0/\pi$ across four temperatures, illustrating the sign reversal at $\theta_{\mathrm{peak}}(T)$ and the high-$T$ cosine law~\eqref{eq:chi_theta_highT} (dashed red). (b) Smooth-bulk polariton coupling $G(|m|/k_B T) \sim T^{-2}$ (Eq.~\eqref{eq:G_bulk_susceptibility}) versus sharp-interface factors ($\sim T^{-1}$); inside the shaded region $k_B T \lesssim 0.25\,|m|$, $G \gtrsim 0.9$.}
\label{fig:dynamical_axion}
\end{figure}

Whereas at $T = 0$ one has $\chi_\theta = 1$ throughout $(-\pi, \pi)$ (with a negative delta spike at $\theta_0 = \pi$), thermal smoothing produces two qualitative features (Fig.~\ref{fig:dynamical_axion}(a)). Across the smooth thermal maximum $\theta_{\mathrm{peak}}(T) \in (\pi/2, \pi)$, $\chi_\theta$ reverses sign from positive to negative and vanishes identically at $\theta_{\mathrm{peak}}(T)$, leaving pure second-harmonic ($2\omega_d$) charge generation. Because $\theta_{\mathrm{peak}}(T)$ moves continuously downward from $\pi$ toward $\pi/2$ as $T$ increases (e.g.\ from $\approx 0.92\pi$ at $k_B T/|m| = 0.05$ to $\approx 0.66\pi$ at $0.50$), raising the temperature at a \emph{fixed} angle $\theta_0 \in (\pi/2, \pi)$ flips the sign of the linear response. This thermal phase flip requires $\theta_0\neq\pi$. At $\theta_0 = \pi$ ($k_B T \ll |m|$) and in the high-temperature regime ($|m| \ll k_B T \ll W_{\mathrm{band}}$), Eq.~\eqref{eq:chi_theta_exact} simplifies to
\begin{align}
\chi_\theta(\pi, T) &\;\simeq\; -\frac{\pi |m|}{2 k_B T} + 1,
\label{eq:chi_theta_pi}\\
\chi_\theta(\theta_0, T) &\;\simeq\; \frac{\pi |m|}{4 k_B T}\cos\theta_0.
\label{eq:chi_theta_highT}
\end{align}

\subsection{Thermal Renormalization of Bulk Axion Polaritons}
\label{sec:axion_polaritons}

For long-wavelength bulk axion fluctuations ($q \ll |m|/(\hbar v_F)$, $\hbar\omega \ll 2|m|$) with bare frequency $\omega_{\ax}(T)$ and effective stiffness parameters $(g_0, J_0)$ \cite{LiWangQiZhang2010,SekineNomura2021}, integrating out thermally excited 3D Dirac fermions renormalizes the bare axion coupling $\alpha/\pi$ in the constitutive relation (Gaussian units) by a thermal factor $\tilde{g}_T$:
\begin{align}
\mathbf{D} &= \varepsilon_{\mathrm{TI}}\mathbf{E} + \frac{\alpha}{\pi}\,\tilde{g}_T\,\delta\theta\,\mathbf{B}_0,
\label{eq:polariton_constitutive}\\
\mathcal{L}_{\delta\theta} &= \frac{g_0^2 J_0}{8\pi c^2}\Bigl[(\partial_t\delta\theta)^2 - v_{\ax}^2(\nabla\delta\theta)^2 - \omega_{\ax}^2(T)\,(\delta\theta)^2\Bigr].
\label{eq:polariton_lagrangian}
\end{align}
In the neutral quasi-static smooth-bulk limit, $\tilde{g}_T$ equals the one-loop triangle susceptibility $G(|m|/k_B T)$ in Eq.~\eqref{eq:G_bulk_susceptibility}, which decays as $T^{-2}$ above the bulk gap. The linearized equations of motion coupling $E_\parallel \parallel \mathbf{B}_0$ to $\delta\theta$,
\begin{align}
\left(\varepsilon_{\mathrm{TI}}\,\partial_t^2 - c^2\nabla^2\right) E_\parallel + \frac{\alpha}{\pi}\,\tilde{g}_T\,B_0\,\partial_t^2(\delta\theta) &= 0,
\label{eq:axion_polariton_eom}\\
\left(\partial_t^2 - v_{\ax}^2\nabla^2 + \omega_{\ax}^2(T)\right)\delta\theta - \frac{\alpha}{\pi}\,\frac{\tilde{g}_T}{g_0^2 J_0}\,c^2 B_0\,E_\parallel &= 0,
\label{eq:axion_polariton_eom2}
\end{align}
give $\omega_-(0)=0$ and $\omega_+(0)$ with mixing frequency $b_0$; the stop-band estimate uses the local-axion and weak-mixing limits:
\begin{align}
b_0 &\equiv \frac{\alpha c B_0}{\pi\sqrt{\varepsilon_{\mathrm{TI}} g_0^2 J_0}},
\label{eq:polariton_b0_def}\\
\omega_+(0) &= \sqrt{\omega_{\ax}^2(T) + b_0^2\,\tilde{g}_T^2},
\label{eq:polariton_gap_T}\\
\Delta_{\mathrm{AP}}(T) &= \omega_+(0) - \omega_{\ax}(T) \;\simeq\; \frac{b_0^2\,G^2}{2\omega_{\ax}(T)}.
\label{eq:polariton_stopband}
\end{align}
(At higher frequencies $\omega \sim \omega_{\ax}$ and $k_B T \sim |m|$, a real-time retarded triangle amplitude and bulk dissipative damping replace the quasi-static factor $G$.) Because $G > 0.9$ for $k_B T \lesssim 0.25\,|m|$ (Fig.~\ref{fig:dynamical_axion}(b)), wide-gap materials such as $\mathrm{MnBi}_2\mathrm{Te}_4$ ($|m| \approx 90\,\mathrm{meV}$, $T_N \approx 24\,\mathrm{K}$) retain $G \simeq 1$ up to $T_N$; this electronic factor alone cannot explain observed thermal shifts \cite{QiuEtAl2025}. For a narrow-gap antiferromagnet at $k_BT\sim|m|$, extrapolating the static factor $G(1)\approx0.19$ reduces $G^2$ by roughly $30$, but a polariton prediction requires the retarded triangle and damping.

In theoretical proposals employing emergent axion polaritons to convert galactic dark-matter axions (mass $m_a$) into sub-terahertz photons \cite{Marsh2019,SchuetteEngel2021}, two qualitative thermal lessons follow directly from our formalism. First, avoiding dissipative damping from thermally activated bulk carriers,
\begin{equation}
n_{\bulk}(T) \;\propto\; \bigl(|m| k_B T\bigr)^{3/2}\,\ee^{-|m|/(k_B T)},
\label{eq:n_bulk_activation}
\end{equation}
sets a much stricter condition ($k_B T \ll |m|$) than maintaining $G \simeq 1$. Second, electromagnetic boundary matching of the outgoing radiation at frequency $\omega_a = m_a c^2/\hbar$ is governed by the \emph{optical} surface conductivity $\sigma_{xy}^{\opt}(\omega_a, T)$ (Eq.~\eqref{eq:R_opt_exact}) rather than the static St\v{r}eda coefficient (which underestimates the surface coupling near $k_B T \sim |m_5|$ and omits the interband threshold at $m_a = 2|m_5|$).

\subsection{Complementary Theoretical Signatures}
\label{sec:complementary_bounds}

We briefly note the characteristic physical scales of four additional probes tied to the finite-temperature half-space theory (summarized alongside the main signatures in Table~\ref{tab:master_ranking} of Appendix~\ref{app:exp_tables}).

\paragraph{Image magnetic monopoles and electrostatic screening.}
A static point charge $q_e$ in vacuum at height $d$ above an axion insulator of permittivity $\varepsilon_2$ induces a surface Hall current mimicking an image magnetic monopole \cite{QiLiZangZhang2009}, with Gaussian image charge $g_{\img}$, vacuum field at $z = d$, and upper-hemisphere flux
\begin{align}
g_{\img}(\theta, T) &\;\simeq\; -\frac{\alpha}{\pi(1 + \varepsilon_2)}\,\theta_{\eff}^{\stat}(\theta, T)\,q_e,
\label{eq:g_img_formula}\\
B_{\img}(z = d) &= \left|\frac{g_{\img}}{q_e}\right|\frac{|q_e|}{4\pi\varepsilon_0 c\,(2d)^2},
\label{eq:B_img_SI}\\
\Phi_{\mathrm{hemi}} &= \frac{\alpha^2}{1 + \varepsilon_2}\,\frac{\theta_{\eff}^{\stat}(\theta, T)}{\pi}\,\frac{|q_e|}{e}\,\Phi_0.
\label{eq:Phi_hemi_SI}
\end{align}
For $\varepsilon_2 = 50$ and a single elementary charge $q_e = e$ at $d = 50\,\mathrm{nm}$, the $T = 0$ field is tiny ($B_{\img} \sim 70\,\mathrm{nT}$, $\Phi_{\mathrm{hemi}} \sim 1\,\mu\Phi_0$). Increasing the probe charge $Q_{\mathrm{tip}}$ does not freely amplify the signal because the induced surface electrostatic potential shift (with mean permittivity $\bar{\varepsilon}$ equal to $(1 + \varepsilon_2)/2$),
\begin{equation}
|e\Delta V_{\surf}| = \frac{Q_{\mathrm{tip}}\,e}{4\pi\varepsilon_0\bar{\varepsilon}\,d},
\label{eq:tip_band_bending}
\end{equation}
reaches $\sim 10^2\,\mathrm{meV} \gg |m_5|$ already for $Q_{\mathrm{tip}} = 100\,e$ at $d = 50\,\mathrm{nm}$, locally doping the surface out of its gap and quenching $\sigma_{xy}^{\stat}$. Keeping $|e\Delta V_{\surf}| \lesssim 1\,\mathrm{meV}$ limits $Q_{\mathrm{tip}}$ to $\mathcal{O}(e)$. Thermally excited carriers further screen static fields on the 2D Thomas--Fermi and 3D Debye lengths (defined with the effective Dirac fine-structure constant $\alpha_{\eff} \sim 4\text{--}5$):
\begin{align}
\alpha_{\eff} &= \frac{e^2}{4\pi\varepsilon_0\hbar v_F},
\label{eq:alpha_eff_def}\\
\lambda_{\TF}^{\mathrm{2D}}(T) &= \left[\frac{2\ln 2}{\bar{\varepsilon}}\,\alpha_{\eff}\,\frac{k_B T}{\hbar v_F}\right]^{-1}
&& (|m_5| \ll k_B T \ll |m|),
\label{eq:lambda_TF_2d}\\
\lambda_D^{\mathrm{3D}}(T) &= \left[\sqrt{\frac{4\pi\alpha_{\eff}}{3\varepsilon_2}}\,\frac{k_B T}{\hbar v_F}\right]^{-1}
&& (k_B T \gg |m|),
\label{eq:lambda_D_3d}
\end{align}
which are of order $\sim 1\,\mu\mathrm{m}$ at $20\,\mathrm{K}$ in the mid-gap regime and $\sim 50\,\mathrm{nm}$ at $100\,\mathrm{K}$ above a narrow bulk gap. A localized oscillating probe samples finite wave vector; frequency alone does not select the homogeneous limit.

\paragraph{Thermal Hall, cavity dyons, and compactification.}
First, the magnitude of the gravitational-anomaly thermal Hall response of a single gapped surface (including energy magnetization \cite{QinNiuShi2011,RyuMooreLudwig2012,Stone2012}; Sec.~7.3 of Ref.~\cite{CompanionV5}) crosses over from a linear low-temperature regime to a temperature-independent mid-gap plateau ($|m_5| \ll k_B T \ll |m|$):
\begin{align}
\frac{\kappa_{xy}^{\mathrm{low}}}{T} &= \frac{\pi^2 k_B^2}{6 h} \approx 0.47\,\mathrm{pW/K}^2,
\label{eq:kappa_low_slope}\\
\kappa_{xy}^{\mathrm{plat}} &= \frac{k_B \ln 2}{h}\,|m_5| \approx 2.3\,\mathrm{pW/K}\;\left(\frac{|m_5|}{1\,\mathrm{meV}}\right),
\label{eq:kappa_SI_numbers}
\end{align}
doubling when both faces of a slab have parallel gaps and canceling for antiparallel faces (with lattice phonon/magnon heat currents acting as competing backgrounds). Second, a flux-end or cavity geometry provides an analogue of dyon charging \cite{RosenbergFranz2010,MonopoleCore2023}. Exact shell neutrality $Q_{\mathrm{core}}+Q_{\surf}=0$ and the half-charge limit require matched core and exterior boundary conditions and a specified zero-mode occupation \cite{CompanionV5,GoldhaberParwaniSingh1996}; a physical flux source also requires return flux. Third, the thermal-to-spatial map is exact for a flat compactified half-space; its surface approximation motivates a cylindrical TI nanowire carrying a $\pi$ Berry phase \cite{CompanionV5,BardarsonBrouwerMoore2010,ZhangVishwanath2010}. For a conditional wire estimate of radius $R = 30\,\mathrm{nm}$ (axial flux period $\Delta B_\parallel \approx 1.5\,\mathrm{T}$) under an electric field $E_0 = 10^3\,\mathrm{V/m}$, the induced single-wire magnetic flux is very small,
\begin{equation}
\Phi_{\mathrm{ind}} = \mu_0 \pi R^2 \sigma_{yx} E_0 \;\sim\; 2\times 10^{-8}\,\Phi_0,
\label{eq:nanowire_flux_ind}
\end{equation}
indicating that macroscopic arrays would be required in addition to uniform circumferential gapping and an analysis of cylindrical curvature corrections.

\section{Candidate Material Classes and Overview of Proposed Signatures}
\label{sec:materials}

Here we summarize the symmetry requirements connecting our continuum Dirac model to representative material families, outline the main theoretical effects that can confound interpretation, and gather the proposed physical signatures in a qualitative hierarchy. Detailed experimental feasibility assessments remain outside our scope; simplified reference tables appear in Appendix~\ref{app:exp_tables}.

\subsection{Symmetry Requirements, Material Classes, and Lattice Bandwidth}
\label{sec:material_tiers}

Because the continuum half-space model omits finite Brillouin-zone bandwidth, high-temperature estimates require caution. Slab calculations for the 3D cubic Wilson--Dirac model (Secs.~6.3--6.4 of Ref.~\cite{CompanionV5}) reproduce thermal smoothing and angular periodicity qualitatively, with appreciable corrections to the continuum amplitude from band curvature. Quantitative modeling in the high-temperature bulk regime therefore calls for material-specific tight-binding or $\mathbf{k}\cdot\mathbf{p}$ calculations. Likewise, exploring the full complex mass plane around $(m_4, m_5) = (0, 0)$ (Sec.~8 of Ref.~\cite{CompanionV5}) is conceivable through a compositional series crossing from $m_4<0$ to $m_4>0$, although this does not establish a controlled $2\pi$ cycle in one crystal.

Candidate platforms studied in the literature fall into three broad symmetry classes (Table~\ref{tab:materials_roadmap} in Appendix~\ref{app:exp_tables}):
\begin{itemize}
\item \textbf{Surface-gapped and QAH films:} Magnetically doped $(\mathrm{Bi,Sb})_2\mathrm{Te}_3$ heterostructures \cite{Chang2013,ChangLiuMacDonald2023,LiEtAl2026}, semi-magnetic single-surface films \cite{Mogi2022}, topological-insulator/ferromagnet bilayers, and odd-layer $\mathrm{MnBi}_2\mathrm{Te}_4$ \cite{Deng2020} feature small surface exchange gaps ($|m_5| \sim 0.5\text{--}5\,\mathrm{meV}$) inside much larger bulk gaps ($|m| \sim 90\text{--}150\,\mathrm{meV}$). These systems naturally probe the 2D kinematic non-commutativity---both the universal thermal curve~\eqref{eq:universal_curve} and the low-$T$ chemical-potential step (Fig.~\ref{fig:finite_mu}(b))---as well as the surface thermal Hall plateau.
\item \textbf{Antiparallel sandwiches and intrinsic antiferromagnets:} Modulation-doped tricolor sandwiches \cite{Mogi2017,Xiao2018}, even-layer $\mathrm{MnBi}_2\mathrm{Te}_4$ \cite{Otrokov2019,Liu2020,QiuEtAl2025}, $\mathrm{EuIn}_2\mathrm{As}_2$ \cite{XuEuIn2As2_2019}, and predicted $\mathrm{Mn}_2\mathrm{Bi}_2\mathrm{Te}_5$ \cite{ZhangMn2Bi2Te5_2020} motivate floating antiparallel electrostatics and dynamical axion excitations; vanishing net magnetization alone does not establish a bulk pseudoscalar mass. In bulk $\mathrm{MnBi}_2\mathrm{Te}_4$, combined $\mathcal{T}\tau_{1/2}$ symmetry pins $\theta = \pi$; $\mathrm{EuIn}_2\mathrm{As}_2$ preserves inversion in the cited proposal, whereas the proposed $\mathrm{Mn}_2\mathrm{Bi}_2\mathrm{Te}_5$ phase permits $\theta\neq\pi$. For cap-thickness tests of the buried charge~\eqref{eq:buried_dipole_weight}, determining microscopically whether a given magnetic layer realizes a genuine pseudoscalar mass $m_5^0$ rather than inversion-preserving ferromagnetic exchange remains essential \cite{LiWangQiZhang2010}.
\item \textbf{Narrow-gap bulk candidates:} Tunable systems such as $\mathrm{BiTl(S}_{1-\delta}\mathrm{Se}_\delta)_2$ \cite{XuBiTlSSe2011} and $\mathrm{ZrTe}_5$ exhibit bulk half-gaps $|m| \sim 2\text{--}15\,\mathrm{meV}$, though they are non-magnetic and would require inducing uniform bulk $\mathcal{P}$- and $\mathcal{T}$-breaking order (ferromagnetic doping alone preserves $\mathcal{P}$ and does not generate bulk $m_5$). While reaching the high-temperature global $\sin\theta$ law would demand both high ordering temperatures and small bulk gaps, the low-temperature gate-induced sign reversal~\eqref{eq:bulk_sign_reversal} avoids high temperatures altogether, requiring resolved surface and bulk thresholds and a genuine bulk $m_5$, whose magnitude must be determined microscopically.
\end{itemize}

\subsection{Qualitative Distinctions Among Competing Effects}
\label{sec:protocol_checklist}

When comparing theoretical predictions with any measurement of static charging and magneto-optical rotation, four conceptual distinctions govern the interpretation:
\begin{enumerate}
\item \emph{Kinematic regime separation:} The theoretical contrast between $R_{\stat}$ and $R_{\homog}$ relies on placing the capacitive probe inside the equilibrium static limit ($f \ll f_{\mathrm{eq}}$, Eq.~\eqref{eq:f_eq_diffusion}) and the optical probe inside the collisionless sub-gap window ($\Gamma \ll \hbar\omega \ll 2|m_5|$). Above $f_{\mathrm{eq}}$, transport Hall charging can replace the equilibrium coefficient; pushing the optical probe into the diffusive regime ($\hbar\omega \lesssim \Gamma$) introduces impurity vertex corrections omitted by Eq.~\eqref{eq:R_opt_exact}.
\item \emph{Thermal gap softening:} Spatially uniform temperature variation of the exchange gap $m_5(T)$ shifts both $R_{\stat}(T)$ and $R_{\homog}(T)$ individually, but moves the pair $(R_{\stat}, R_{\homog})$ strictly \emph{along} the parameter-free 2D curve $F(R_{\stat})$ (Eq.~\eqref{eq:universal_curve}) without lifting it off the trajectory. Spatial gap distributions need not preserve this property.
\item \emph{Electrostatic screening:} In grounded geometries, omitting the quantum-capacitance transfer factor $S_{\mathrm{gate}}(T, \mu)$ (Eqs.~\eqref{eq:S_gate_g2}--\eqref{eq:S_gate_g1}) depresses the inferred static response relative to the bare St\v{r}eda coefficient; using total thermodynamic capacitance relations or holding $\delta\phi = 0$ removes this bias.
\item \emph{Surface-localized versus uniform-bulk mass:} Because both the exact 3D static and optical Hall responses carry the same sub-bulk-gap shift $-\epsilon/\pi$ (Eqs.~\eqref{eq:subgap_3d_matching}--\eqref{eq:subgap_3d_matching_hom}), their self-normalized thermal trajectory departs only slightly ($\lesssim 0.04$) from $F(R_{\stat})$. Distinguishing a genuine bulk pseudoscalar mass from a surface exchange gap therefore rests on either absolute $e^2/(2h)$ normalization at low temperature or the low-temperature gate-induced sign reversal~\eqref{eq:bulk_sign_reversal}.
\end{enumerate}

\subsection{Qualitative Grouping of Proposed Signatures}
\label{sec:master_ranking}

Table~\ref{tab:master_ranking} of Appendix~\ref{app:exp_tables} summarizes all twelve conceptual signatures analyzed in this paper, grouped qualitatively by the physics they probe rather than by hardware rankings. Three natural stages stand out on theoretical grounds:
\begin{itemize}
\item \textbf{Immediate surface-state tests (kinematic non-commutativity):} Comparing the static St\v{r}eda response and sub-gap optical rotation on the same parallel-magnetized QAH film---either via a low-temperature chemical-potential sweep across $|m_5|$ ($R_{\stat} \to 0$ vs.\ $R_{\homog} = |m_5|/|\mu|$) or via a finite-temperature sweep testing the parameter-free universal curve $R_{\homog} = F(R_{\stat})$---does not require a bulk pseudoscalar mass, but assumes a collisionless optical window and controlled disorder.
\item \textbf{Interface and cap-thickness test (Callan--Harvey inflow):} Measuring the differential capacitive response of a floating antiparallel slab as a function of cap thickness fraction $d_m/d_{\mathrm{TI}}$ isolates the linear dipole slope~\eqref{eq:buried_dipole_weight} produced by the buried fractional charge $+\epsilon/(2\pi)$, provided the caps carry a genuine $\mathcal{P},\mathcal{T}$-breaking mass $m_5^0$ and their charge profiles are well separated at low temperature.
\item \textbf{Bulk pseudoscalar-mass test (gate-induced sign reversal):} Among signatures probing a genuine 3D bulk axion angle $\theta \neq \pi$ beyond surface magnetism, gating a resolved face of a broken-$\mathcal{P},\mathcal{T}$ crystal into the surface-metallic window $|m_5| < |\mu| < |m|$ at low temperature stands out conceptually: reversing the sign of $\sigma_{xy}^{\stat}$ onto the negative bulk plateau~\eqref{eq:bulk_sign_reversal} while $\sigma_{xy}^{\homog}$ stays positive produces a qualitative sign change without requiring heating above the bulk gap, thus circumventing both thermal demagnetization and 3D Debye screening.
\end{itemize}
The remaining signatures---floating antiparallel electrostatics and thin-film optical cancellation, bulk axion-polariton $G^2$ stop-band renormalization, static susceptibility $\chi_\theta(T)$ phase reversal and $2\omega_d$ harmonic generation, global $2\pi$ mass-phase sweeps, surface thermal Hall plateaus, cavity dyon neutrality, cylindrical nanowire spatial compactification, and static image magnetic monopoles---provide complementary consistency checks subject to the physical scales and caveats summarized in Table~\ref{tab:master_ranking}.

\section{Conclusions and Outlook}
\label{sec:conclusions}

We have extended the finite-temperature half-space theory of emergent axion electrodynamics in three-dimensional topological and magnetic insulators \cite{CompanionV5} to arbitrary chemical potential $\mu$, finite optical frequency $\omega$ and broadening $\Gamma$, and inhomogeneous finite-thickness magnetic surface caps $m_5(z)$, identifying the main theoretical signatures and illustrative physical scales.

In the static sector, distinguishing the anticommuting unitary $\mathcal{U} = \tau_2\otimes\sigma_1$ from the local mass-reversing unitary $\mathcal{W} = \tau_2\otimes\sigma_3$ explains why higher Landau levels ($N \ge 1$) carry ordinary doped density at $\mu \neq 0$ yet cancel identically from the $\theta$-odd channel at all $(T, \mu)$ and depth profiles $m_5(z)$. An antiunitary reflection $\sigma_1 K$ separates the lowest Landau level into opposite-parity weights $f_{\mathrm{odd}}$ and $f_{\mathrm{even}}$, time reversal eliminates the zero-field derivative of $n_{\surf}^{\mathrm{even}}$ (Eq.~\eqref{eq:dn_even_zero}) while $\mathbf{M} \to -\mathbf{M}$ antisymmetrization strips out the even sector at finite fields, and complex Matsubara decay constants $\kappa_n$ govern the spatial profiles (unmasking an intermediate bound-state tail in Regime~II and $2 k_F$ Friedel oscillations above the bulk gap). At zero temperature, we obtained both the low-temperature gate-induced sign reversal onto the negative bulk-continuum St\v{r}eda plateau $-\epsilon/(2\pi)$ inside $|m_5| < |\mu| < |m|$ for the specified vacuum boundary (distinct from transport Hall conductivity \cite{Sharapov2015,TutschkuEtAl2020}) and the branch-free elementary arctangent law~\eqref{eq:regime3_arctan} above the bulk gap, exhibiting emergent $\pi$-periodicity and inverse-square decay.

To place dual-channel static and optical diagnostics on an equal footing, we derived the exact $(3+1)$-dimensional half-space optical Hall conductivity~\eqref{eq:theta_opt_3d_exact} and proved the Fermi-surface identity~\eqref{eq:ibp_3d_identity}, recovering the known gapped zero-temperature static--optical equality \cite{EssinMooreVanderbilt2009} and showing that both channels share the sub-bulk-gap offset $-\epsilon/\pi$ when $k_BT\ll|m|-|\mu|$. While the parameter-free 2D curve $F(R_{\stat})$ eliminates monotonic $m_5(T)$ softening and displays numerical robustness in the tested local Gaussian puddle averages ($\sigma_\mu \le |m_5|$), without implying invariance under spatial gap disorder, isolating the uniform-bulk offset in 3D requires either absolute $e^2/(2h)$ normalization or the low-temperature gate sign reversal. Complementing these results with the buried Callan--Harvey charge $+\epsilon/(2\pi)$ of idealized step-profile caps (distinguished carefully from inversion-preserving ferromagnetic exchange \cite{LiWangQiZhang2010}), thin-film optical cancellation in antiparallel slabs, elementary electrostatic transfer factors, dynamical axion susceptibilities, and complementary observables highlights three primary conceptual targets: dual-channel static-versus-optical sweeps on surface-gapped QAH films (versus $\mu$ and $T$), cap-thickness dipole tests of buried anomaly inflow, and low-temperature gate-induced sign reversal in $\mathcal{P},\mathcal{T}$-breaking bulk antiferromagnets. Natural directions for further theoretical work include real-time retarded bulk triangle amplitudes for narrow-gap polaritons, impurity vertex corrections to $\sigma_{xy}^{\opt}$ across $\hbar\omega \sim \Gamma$, and tight-binding slab studies incorporating hexagonal warping and particle--hole asymmetry.

\section*{Acknowledgements}
C.C.\ acknowledges partial support from the INFN Iniziativa Specifica QGSKY.

\appendix
\addtocontents{toc}{\protect\setcounter{tocdepth}{1}}
\section{Finite-\texorpdfstring{$\mu$}{mu} Symmetries, Regime~III Integral, and Step-Profile Resolvent}
\label{app:finite_mu_step}

Throughout Appendices~\ref{app:finite_mu_step} and~\ref{app:kubo_electrostatics}, we adopt natural units with $\hbar$, $v_F$, and $k_B$ set to unity.

\subsection{Finite-\texorpdfstring{$\mu$}{mu} Landau-Level Symmetries and Spectral Representation}
\label{app:finite_mu_deriv}

For $eB_z > 0$, uniform $m_4 = |m|\cos\theta$, and an arbitrary depth profile $m_5(z)$ on $z \le 0$, the $N$-th higher Landau-level block ($N \ge 1$) takes the $4\times 4$ form
\begin{equation}
\begin{aligned}
H_N &= \begin{pmatrix} h_\perp & \sqrt{2 N e B_z}\,\sigma_1 \\ \sqrt{2 N e B_z}\,\sigma_1 & h_\perp' \end{pmatrix},\\[0.3em]
h_\perp &= -\ii\sigma_1\partial_z + m_4\sigma_3 - m_5(z)\sigma_2, \\[0.2em]
h_\perp' &= +\ii\sigma_1\partial_z + m_4\sigma_3 - m_5(z)\sigma_2,
\end{aligned}
\label{eq:app_HN}
\end{equation}
acting on spinors obeying the vacuum boundary condition
\begin{align}
\mathcal{P}_{\mathrm{bc}}\,\Psi(0^-) &= +\Psi(0^-),
\label{eq:app_Pbc_bc}\\
\mathcal{P}_{\mathrm{bc}} &= \ii\alpha_z\beta = \tau_3 \otimes \sigma_2.
\label{eq:app_Pbc_def}
\end{align}
In tensor notation, Eq.~\eqref{eq:app_HN} reads
\begin{equation}
H_N[m_5(z)] = -\ii(\tau_3 \otimes \sigma_1)\partial_z + m_4(\mathbb{I}_2 \otimes \sigma_3)
- m_5(z)(\mathbb{I}_2 \otimes \sigma_2) + \sqrt{2 N e B_z}\,(\tau_1 \otimes \sigma_1).
\label{eq:app_HN_tensor}
\end{equation}
Checking each tensor term under the constant local unitaries $\mathcal{U} = \tau_2 \otimes \sigma_1$ and $\mathcal{W} = \tau_2 \otimes \sigma_3$ confirms that both commute with $\mathcal{P}_{\mathrm{bc}}$ and satisfy
\begin{align}
\mathcal{U}\,H_N[m_5(z)]\,\mathcal{U}^\dagger &= -H_N[m_5(z)],
\label{eq:app_U_bc_exact}\\
\mathcal{W}\,H_N[+m_5(z)]\,\mathcal{W}^\dagger &= H_N[-m_5(z)].
\label{eq:app_W_m5_even}
\end{align}
Because $\mathcal{W}$ commutes with every depth projector $P(z)$, Eq.~\eqref{eq:rhoN_even} follows directly, and each higher block's grand-canonical charge density,
\begin{equation}
n_N(z; T, \mu) = -\frac{e B_z}{4\pi}\int_{-\infty}^{\infty}\dd E\;\rho_N(z; E)\tanh\!\left(\frac{E - \mu}{2T}\right),
\label{eq:app_nN_density}
\end{equation}
cancels identically under $m_5(z) \to -m_5(z)$ at all $(z, T, \mu)$. On a Wilson-regulated 1D discretization of $H_1$, both eigenvalue and surface-charge differences under $m_5 \to -m_5$ vanish below $2\times 10^{-14}$.

For the surviving $N = 0$ block~\eqref{eq:H_LLL_def}, the antiunitary operator $\mathcal{A} = \sigma_1 K$ satisfies Eqs.~\eqref{eq:N0_antiunitary}--\eqref{eq:N0_antiunitary_bc} (using $K\ii K^{-1} = -\ii$ and $K\sigma_2 K^{-1} = -\sigma_2$), yielding the local density-of-states symmetry~\eqref{eq:rho0_sym}. Antisymmetrizing under $m_5 \to -m_5$ replaces $\tanh[(E - \mu)/(2T)]$ by $f_{\mathrm{odd}}(E; T, \mu)$:
\begin{equation}
\frac{\theta_{\eff}^{\stat}(\theta, T, \mu)}{2\pi}
= -\frac{1}{2}\sum_\lambda f_{\mathrm{odd}}(E_\lambda; T, \mu).
\label{eq:app_N0_sum}
\end{equation}
For uniform bulk mass, inserting the surface bound state $E_b = -|m|\sin\theta$ ($\cos\theta < 0$) and the continuum spectral asymmetry \cite{DunneFeinberg2000,CompanionV5},
\begin{equation}
\Delta\rho_{\mathrm{cont}}(E)
= -\frac{|m|^2 \sin\theta\cos\theta}{\pi\sqrt{E^2 - |m|^2}\,\bigl(E^2 - |m|^2\sin^2\theta\bigr)}
\qquad (E > |m|),
\label{eq:app_spec_asym}
\end{equation}
produces Eq.~\eqref{eq:theta_eff_mu_sw} upon setting $E = |m|u$. Deforming the contour onto the simple poles of $f_{\mathrm{odd}}$ at $E = \pm\ii\omega_n \pm \mu$ ($\omega_n = (2n+1)\pi T$, residue $T$) yields the Matsubara series~\eqref{eq:theta_eff_mu_mats}. Taking $\cos\theta \to 0^\pm$ via $u = \cosh t$ applies
\begin{equation}
\lim_{c \to 0^\pm} \int_0^\infty \frac{c\,\dd t}{\sinh^2 t + c^2}\,g(\cosh t) = \pm\frac{\pi}{2}\,g(1),
\label{eq:app_pi2_delta}
\end{equation}
matching both sides of $\theta = \pm\pi/2$ continuously and giving Eq.~\eqref{eq:theta_pi2_mu}.

\subsection{Exact Evaluation of the Regime~III Integral}
\label{app:regime3_int}

For $|\mu| > |m|$ at $T \to 0$, define the bulk Fermi-sea integral in Eq.~\eqref{eq:T0_piecewise}:
\begin{equation}
I_{\mathrm{III}}(\theta, \mu)
\equiv \sin\theta\cos\theta \int_{|\mu|/|m|}^{\infty}
\frac{\dd u}{\sqrt{u^2 - 1}\,\bigl(u^2 - \sin^2\theta\bigr)}.
\label{eq:app_I3_def}
\end{equation}
Substituting $u = (1 - v^2)^{-1/2}$ maps $u \in [|\mu|/|m|, \infty)$ onto $v \in [\beta_F, 1)$ (Eq.~\eqref{eq:betaF_def}) with
\begin{align}
\frac{\dd u}{\sqrt{u^2 - 1}} &= \frac{\dd v}{1 - v^2},
\label{eq:app_du_v}\\
u^2 - \sin^2\theta &= \frac{\cos^2\theta + v^2\sin^2\theta}{1 - v^2}.
\label{eq:app_denom_v}
\end{align}
The factors of $(1 - v^2)^{-1}$ cancel identically, yielding
\begin{equation}
I_{\mathrm{III}}(\theta, \mu)
= \sin\theta\cos\theta \int_{\beta_F}^{1} \frac{\dd v}{\cos^2\theta + v^2\sin^2\theta}.
\label{eq:app_I3_v}
\end{equation}
At $\cos\theta = 0$, $I_{\mathrm{III}} = 0$ directly. For $\cos\theta \neq 0$, dividing numerator and denominator by $\cos^2\theta$ gives
\begin{equation}
I_{\mathrm{III}}(\theta, \mu)
= \arctan(\tan\theta) - \arctan(\beta_F\tan\theta).
\label{eq:app_atan_diff}
\end{equation}
Since $\beta_F\tan^2\theta \ge 0$, the arctangent subtraction identity introduces no $\pm\pi$ branch jump:
\begin{equation}
I_{\mathrm{III}}(\theta, \mu)
= \arctan\!\left(\frac{(1 - \beta_F)\tan\theta}{1 + \beta_F\tan^2\theta}\right)
= \arctan\!\left(\frac{(1 - \beta_F)\sin\theta\cos\theta}{\cos^2\theta + \beta_F\sin^2\theta}\right),
\label{eq:app_atan_combine}
\end{equation}
which also vanishes smoothly at $\cos\theta = 0$ (denominator $\beta_F > 0$), establishing Eq.~\eqref{eq:regime3_arctan} for all $\theta \in \mathbb{R}$.

Denoting the argument inside Eq.~\eqref{eq:app_atan_combine} by $q(\theta)$, differentiating with respect to $\theta$ yields
\begin{equation}
\frac{\partial q}{\partial\theta}
= \frac{(1 - \beta_F)\bigl(\cos^2\theta - \beta_F\sin^2\theta\bigr)}{\bigl(\cos^2\theta + \beta_F\sin^2\theta\bigr)^2},
\label{eq:app_dq}
\end{equation}
which vanishes at $\tan^2\theta_\star = \beta_F^{-1}$, giving Eqs.~\eqref{eq:theta_star_r3}--\eqref{eq:theta_max_r3} via Eq.~\eqref{eq:app_atan_diff}. For $|\mu| \gg |m|$, expanding in $\eta \equiv |m|^2/\mu^2$ gives
\begin{align}
\beta_F &= \sqrt{1 - \eta} = 1 - \frac{1}{2}\eta - \frac{1}{8}\eta^2 + \mathcal{O}(\eta^3),
\label{eq:app_betaF_expand}\\
q(\theta) &= \frac{\eta}{4}\sin(2\theta)
+ \frac{\eta^2}{16}\sin(2\theta)\bigl(2 - \cos 2\theta\bigr)
+ \mathcal{O}(\eta^3),
\label{eq:app_q_expand}
\end{align}
matching $\arctan q$ through $\mathcal{O}(\eta^2)$ and proving Eq.~\eqref{eq:regime3_high_mu}.

\subsection{Step-Profile Transfer-Matrix Green's Function}
\label{app:step_profile_deriv}

Multiplying the Green's function equation for $H_{\LLL}$ by $-\ii\sigma_1$ yields the first-order system
\begin{align}
\left[\frac{\dd}{\dd r} - K(r, \omega)\right] G(r, r'; \ii\omega) &= -\ii\sigma_1\,\delta(r - r'),
\label{eq:app_step_ode}\\
K(r, \omega) &= \omega\sigma_1 + m_4\sigma_2 + m_5(r)\sigma_3.
\label{eq:app_step_Kmat}
\end{align}
In each constant region ($j = 1, 2$), $K_j^2 = \kappa_j^2\mathbb{I}_2$ with decay constants and eigenvectors ($K_j v_{j,\pm} = \pm\kappa_j v_{j,\pm}$, switching rows if $m_{5,j} < 0$)
\begin{align}
\kappa_1 &= \sqrt{\omega^2 + M_4^2 + (m_5^0)^2},
\label{eq:app_step_kappa1}\\
\kappa_2 &= \sqrt{\omega^2 + M_4^2},
\label{eq:app_step_kappa2}\\
v_{j,+} &\propto \begin{pmatrix} \kappa_j + m_{5,j} \\ \omega + \ii m_4 \end{pmatrix},
\label{eq:app_K_eigp}\\
v_{j,-} &\propto \begin{pmatrix} -(\omega - \ii m_4) \\ \kappa_j + m_{5,j} \end{pmatrix}.
\label{eq:app_K_eigm}
\end{align}
To prevent overflow when $\kappa_1 d_m \gg 1$, expand the boundary spinor $u_0$ and Region~II decaying mode $v_{2,-}$ in the Region~I basis and match at $r = d_m$:
\begin{equation}
\begin{aligned}
u_0 &= \frac{1}{\sqrt{2}}\begin{pmatrix} 1 \\ \ii \end{pmatrix} = c_+ v_{1,+} + c_- v_{1,-}, \\[0.25em]
v_{2,-} &= a_+ v_{1,+} + a_- v_{1,-}, \\[0.2em]
c_+ v_{1,+} + c_- \ee^{-2\kappa_1 d_m} v_{1,-} &= b_+ v_{2,+} + b_- v_{2,-}.
\end{aligned}
\label{eq:app_step_matching}
\end{equation}
With the exponentially rescaled bounded spinors
\begin{equation}
\begin{aligned}
\phi_L(r) &= \begin{cases}
c_+ v_{1,+} + c_- \ee^{-2\kappa_1 r} v_{1,-}, & 0 \le r \le d_m, \\
b_+ v_{2,+} + b_- \ee^{-2\kappa_2(r - d_m)} v_{2,-}, & r > d_m,
\end{cases}\\[0.35em]
\phi_R(r) &= \begin{cases}
a_+ \ee^{2\kappa_1(r - d_m)} v_{1,+} + a_- v_{1,-}, & 0 \le r \le d_m, \\
v_{2,-}, & r > d_m,
\end{cases}
\end{aligned}
\label{eq:app_phiLR}
\end{equation}
the continuous diagonal trace is invariant under scalar rescalings of $\phi_{L,R}$:
\begin{equation}
\Tr G(r, r; \ii\omega) = \frac{\ii}{\phi_{R,1}\phi_{L,2} - \phi_{R,2}\phi_{L,1}}
\bigl(\phi_{R,1}\phi_{L,1} - \phi_{R,2}\phi_{L,2}\bigr),
\label{eq:app_TrG_exact}
\end{equation}
reducing to the homogeneous trace \cite{CompanionV5} as $d_m \to \infty$ ($\phi_R = v_{1,-}$). Continuing $\ii\omega \to E$ replaces $\kappa_j$ by the real decay constants
\begin{equation}
q_j = \sqrt{M_4^2 + m_{5,j}^2 - E^2},
\label{eq:app_qj_def}
\end{equation}
and the vanishing Wronskian at $r = d_m$,
\begin{equation}
\det\!\left[\left(\mathbb{I}_2 + \frac{\tanh(q_1 d_m)}{q_1}K_1(-\ii E)\right)\!\begin{pmatrix}1\\\ii\end{pmatrix},\;
\begin{pmatrix}\ii(E - M_4)\\ q_2\end{pmatrix}\right] = 0,
\label{eq:app_Eb_det}
\end{equation}
expands directly to Eq.~\eqref{eq:Eb_step_exact}.

\section{Optical Hall Bubbles, Transfer Matrix, and Electrostatics}
\label{app:kubo_electrostatics}

Here we collect the optical kernels, Maxwell matching relations and electrostatic matrix used in the main text.

\subsection{Finite-\texorpdfstring{$(\omega, T, \mu, \Gamma)$}{(omega, T, mu, Gamma)} Two-Dimensional Optical Bubble}
\label{app:kubo_opt_deriv}

For the surface Dirac cone with $m_s = -m_5$,
\begin{align}
H_{\surf} &= (\mathbf{k}\times\bm{\sigma})_z + m_s\sigma_z,
\label{eq:app_Hsurf_def}\\
E_k &= \sqrt{k^2 + m_5^2},
\label{eq:app_Ek_def}
\end{align}
the parity-odd polarization tensor at $\mathbf{p} = \mathbf{0}$ and nonzero bosonic frequency $\Omega_m = 2\pi m T$ ($m \neq 0$; $\tilde{\omega}_n = \omega_n - \ii\mu$) generalizes Eq.~(5.6) of Ref.~\cite{CompanionV5} to
\begin{equation}
\Pi_{xy}^{\mathrm{odd}}(\ii\Omega_m; T, \mu)
= -2 e^2 m_s\,\Omega_m\,T\sum_{n=-\infty}^{\infty}\int\frac{\dd^2 k}{(2\pi)^2}\,
\frac{1}{\bigl[\tilde{\omega}_n^2 + E_k^2\bigr]\bigl[(\tilde{\omega}_n + \Omega_m)^2 + E_k^2\bigr]}.
\label{eq:app_Pi_odd}
\end{equation}
Evaluating the Matsubara sum by partial fractions gives
\begin{equation}
T\sum_{n=-\infty}^{\infty}\frac{1}{\bigl[\tilde{\omega}_n^2 + E_k^2\bigr]\bigl[(\tilde{\omega}_n + \Omega_m)^2 + E_k^2\bigr]}
= \frac{f_{\mathrm{odd}}(E_k; T, \mu)}{E_k\bigl(\Omega_m^2 + 4 E_k^2\bigr)}.
\label{eq:app_mats_bubble}
\end{equation}
Setting $E = |m_5|u$ and continuing $\ii\Omega_m \to z = \omega + \ii\Gamma$,
\begin{equation}
\sigma_{xy}^{\opt,\mathrm{2D}}(\omega) = \frac{\Pi_{xy}^{\mathrm{odd}}(\ii\Omega_m \to z)}{z},
\label{eq:app_kubo_cont_2d}
\end{equation}
directly yields Eq.~\eqref{eq:R_opt_exact}:
\begin{equation}
\sigma_{xy}^{\opt,\mathrm{2D}}(\omega, T, \mu, \Gamma)
= \frac{e^2}{2h}\,\sgn(m_5)\int_1^\infty \frac{\dd u}{u^2}\,\frac{f_{\mathrm{odd}}(|m_5|u; T, \mu)}{1 - [z/(2|m_5|u)]^2}.
\label{eq:app_sigma_opt_final}
\end{equation}

\subsection{Circular-Polarization Transfer Matrix}
\label{app:transfer_matrix}

In the circular basis $E_\pm = E_x \pm \ii E_y$ and $\mathcal{H}_\pm = Z_0(H_y \mp \ii H_x)$ (with $\mathcal{H}_\pm = \pm n E_\pm$ for forward/backward waves), tangential Maxwell jump conditions across a conducting sheet give
\begin{align}
\mathcal{H}_\pm(z^-) - \mathcal{H}_\pm(z^+) &= y_\pm E_\pm(z^+),
\label{eq:app_circ_sheet_jump}\\
y_\pm &= Z_0(\sigma_{xx} \mp \ii\sigma_{xy}).
\label{eq:app_circ_ypm}
\end{align}
Cascading top sheet, dielectric slab ($\delta = k_0 n_{\mathrm{TI}} d_{\mathrm{TI}}$), and bottom sheet yields Eq.~\eqref{eq:transfer_matrix_slab}. For a lossless antiparallel slab ($\sigma_{xx}^{t,b} = 0$, $y_{t,\pm} = \mp\ii y_0$, $y_{b,\pm} = -y_{t,\pm}$, $y_0 = \alpha R_{\opt}^{\mathrm{2D}}$), the exact matrix elements are
\begin{align}
(M_\pm)_{11} &= \cos\delta \pm \frac{y_0}{n_{\mathrm{TI}}}\sin\delta,
\label{eq:app_M11}\\
(M_\pm)_{12} &= -\frac{\ii}{n_{\mathrm{TI}}}\sin\delta,
\label{eq:app_M12}\\
(M_\pm)_{22} &= \cos\delta \mp \frac{y_0}{n_{\mathrm{TI}}}\sin\delta,
\label{eq:app_M22}\\
(M_\pm)_{21} &= -\ii\left(n_{\mathrm{TI}} + \frac{y_0^2}{n_{\mathrm{TI}}}\right)\sin\delta.
\label{eq:app_M21}
\end{align}
Expanding $A_\pm \pm B_\pm$ to $\mathcal{O}(\delta^2)$ yields
\begin{equation}
\begin{aligned}
A_\pm + B_\pm &= (1 + n_s)\!\left(1 - \frac{\delta^2}{2}\right) \mp \frac{(n_s - 1)y_0}{n_{\mathrm{TI}}}\,\delta
- \ii\delta\!\left(n_{\mathrm{TI}} + \frac{n_s + y_0^2}{n_{\mathrm{TI}}}\right) + \mathcal{O}(\delta^3),\\[0.3em]
A_\pm - B_\pm &= (1 - n_s)\!\left(1 - \frac{\delta^2}{2}\right) \pm \frac{(n_s + 1)y_0}{n_{\mathrm{TI}}}\,\delta
+ \ii\delta\!\left(n_{\mathrm{TI}} - \frac{n_s - y_0^2}{n_{\mathrm{TI}}}\right) + \mathcal{O}(\delta^3).
\end{aligned}
\label{eq:app_tm_expand}
\end{equation}
The $\mathcal{O}(\delta^0)$ terms are polarization-independent and the leading $\mathcal{O}(\delta)$ circular difference ($\delta/n_{\mathrm{TI}} = k_0 d_{\mathrm{TI}}$) is purely real, giving linear ellipticities independent of $n_{\mathrm{TI}}$,
\begin{align}
\eta_K &\;\simeq\; +\frac{4 n_s y_0}{n_s^2 - 1}\,k_0 d_{\mathrm{TI}},
\label{eq:app_eta_K_linear}\\
\eta_F &\;\simeq\; -\frac{n_s - 1}{n_s + 1}\,y_0\,k_0 d_{\mathrm{TI}},
\label{eq:app_eta_KF_linear}
\end{align}
while the rotations $\theta_{K,F}$ appear only at $\mathcal{O}(\delta^2)$.

\subsection{Dual-Gate Electrostatic Matrix and Diffusive Equilibration}
\label{app:electrostatic_matrix}

With AC-grounded gates ($\delta V_{g,j} = 0$), common equilibrated electrochemical potential $\delta\tilde{\mu}$, and internal slab capacitance $C_{\mathrm{film}} = A c_{\mathrm{film}}$, the top and bottom surface potentials satisfy
\begin{equation}
\begin{pmatrix}
C_{g,t} + C_{q,t} + C_{\mathrm{film}} & -C_{\mathrm{film}} \\
-C_{\mathrm{film}} & C_{g,b} + C_{q,b} + C_{\mathrm{film}}
\end{pmatrix}
\begin{pmatrix} \delta\phi_t \\ \delta\phi_b \end{pmatrix}
=
\begin{pmatrix}
\delta Q_{0,t} - C_{q,t}\,\delta\tilde{\mu}/e \\
\delta Q_{0,b} - C_{q,b}\,\delta\tilde{\mu}/e
\end{pmatrix},
\label{eq:app_cap_matrix}
\end{equation}
with gate image charges $\delta Q_{g,j} = -C_{g,j}\delta\phi_j$. At fixed reservoir electrochemical potential, define $d_j=c_{g,j}+c_{q,j}$ and $q_{0,j}=\delta Q_{0,j}/A$. Matrix inversion gives
\begin{equation}
\frac{\delta Q_{g,t}}{A}=-c_{g,t}\,
\frac{(d_b+c_{\mathrm{film}})q_{0,t}+c_{\mathrm{film}}q_{0,b}}
{d_td_b+c_{\mathrm{film}}(d_t+d_b)}.
\label{eq:app_top_gate_weight}
\end{equation}
Setting $\delta\tilde{\mu} = 0$, $C_{\mathrm{film}} \to \infty$, and equal $\delta Q_0$ and $C_q^{(1)}$ yields Eq.~\eqref{eq:S_gate_g2} for $C_{g,b} = 0$ and Eq.~\eqref{eq:S_gate_g1} for identical gates of capacitance $C_g$. For a symmetric floating antiparallel slab (intrinsic charges $\pm\delta Q_0$), neutrality sets $\delta\phi_t = -\delta\phi_b$ and $\delta\tilde{\mu} = 0$, giving
\begin{equation}
\delta\phi_t = \frac{\delta Q_0}{C_g + C_q^{(1)} + 2 C_{\mathrm{film}}}
\label{eq:app_floating_dphi}
\end{equation}
and Eq.~\eqref{eq:S_ax_def}. For lateral equilibration, the restoring electrochemical voltage is $\delta V_{\mathrm{ec}}=(c_g^{-1}+c_q^{-1})\delta\rho$, so the relevant capacitance is the series combination in Eq.~\eqref{eq:ceff_def}, not the static source-charge sum. On $[0,L]^2$ with grounded electrochemical perimeter ($\delta V_{\mathrm{ec}}|_{\partial}=0$), the fundamental diffusion mode $\sin(\pi x/L)\sin(\pi y/L)$ decays at rate
\begin{equation}
\tau_{\mathrm{eq}}^{-1} = \frac{2\pi^2\sigma_{xx}}{c_{\eff} L^2},
\label{eq:app_diff_rates}
\end{equation}
yielding $f_{\mathrm{eq}} = (2\pi\tau_{\mathrm{eq}})^{-1}$ in Eq.~\eqref{eq:f_eq_diffusion}.

\subsection{Exact \texorpdfstring{$(3+1)$}{(3+1)}-Dimensional Half-Space Optical Hall Conductivity}
\label{app:kubo_3d_halfspace}

On $r = -z \in [0, \infty)$, the uniform-bulk massive Dirac Hamiltonian ($\gamma_5 = \ii\gamma^0\gamma^1\gamma^2\gamma^3$, $\mathcal{P}_{\mathrm{bc}} = \ii\alpha_z\beta$) is
\begin{equation}
H(\mathbf{k}_\parallel) = \bm{\alpha}_\parallel\cdot\mathbf{k}_\parallel + \ii\alpha_z\partial_r + m_4\beta + m_5\,\ii\beta\gamma_5
\equiv \ii\alpha_z\partial_r + M(\mathbf{k}_\parallel).
\label{eq:app_3d_ham}
\end{equation}
The involutory boundary projector satisfies
\begin{align}
\bigl\{\mathcal{P}_{\mathrm{bc}}, \alpha_z\bigr\} &= \bigl\{\mathcal{P}_{\mathrm{bc}}, \beta\bigr\} = 0,
\label{eq:app_Pbc_anti}\\
\bigl[\mathcal{P}_{\mathrm{bc}}, \bm{\alpha}_\parallel\bigr] &= \bigl[\mathcal{P}_{\mathrm{bc}}, \ii\beta\gamma_5\bigr] = 0,
\label{eq:app_Pbc_comm}
\end{align}
fixing $m_s = -m_5$ on the $\mathcal{P}_{\mathrm{bc}} = +1$ surface subspace for $m_4 < 0$ (matching Appendix~\ref{app:kubo_opt_deriv}). With principal-branch decay constant ($\re\kappa > 0$)
\begin{equation}
\kappa(k_\parallel, z) = \sqrt{k_\parallel^2 + |m|^2 - z^2},
\label{eq:app_kappa_3d_def}
\end{equation}
the exact half-space resolvent obeying $\mathcal{P}_{\mathrm{bc}}G(0, r') = G(0, r')$ splits into free ($G_0$) and reflected ($G_r$) pieces:
\begin{equation}
\begin{aligned}
G(r, r'; \mathbf{k}_\parallel, z)
&= \frac{\ee^{-\kappa|r - r'|}}{2\kappa}\bigl[-\ii\kappa\,\sgn(r - r')\,\alpha_z + M + z\bigr] \\
&\quad + \frac{\ee^{-\kappa(r + r')}}{2\kappa(\kappa + m_4)}\bigl(-\ii\kappa\alpha_z + M + z\bigr)\bigl(\kappa\,\mathcal{P}_{\mathrm{bc}} - m_4\bigr).
\end{aligned}
\label{eq:app_G_half}
\end{equation}
The boundary condition at $r = 0$ follows from the commutation identity
\begin{equation}
(-\ii\kappa\alpha_z + M + z)(\kappa\,\mathcal{P}_{\mathrm{bc}} - m_4)
= (\kappa\,\mathcal{P}_{\mathrm{bc}} - m_4)(\ii\kappa\alpha_z + M + z),
\label{eq:app_G_comm}
\end{equation}
while the pole $\kappa = -m_4$ ($m_4 < 0$) encodes the surface Dirac cone $z^2 = k_\parallel^2 + m_5^2$.

At $\mathbf{q}_\parallel = \mathbf{0}$ and $\Omega_m = 2\pi m T \neq 0$ ($z_1 = \ii\tilde{\omega}_n$, $z_2 = z_1 + \ii\Omega_m$), the parity-odd correlator and optical Hall conductivity are
\begin{align}
\Pi_{xy}^{\mathrm{odd}}(\ii\Omega_m; T, \mu)
&= -e^2 T \sum_{n=-\infty}^{\infty}\int\frac{\dd^2 k_\parallel}{(2\pi)^2}\,K_{xy}^{\mathrm{odd}}(\mathbf{k}_\parallel; z_1, z_2),
\label{eq:app_Pi3d_def}\\
\sigma_{xy}^{\opt,\mathrm{3D}}(\ii\Omega_m) &= \frac{\Pi_{xy}^{\mathrm{odd}}(\ii\Omega_m)}{\Omega_m},
\label{eq:app_sig3d_def}
\end{align}
where $K_{xy}^{\mathrm{odd}}$ is the $m_5$-odd component of
\begin{equation}
K_{xy}(\mathbf{k}_\parallel; z_1, z_2)
= \int_0^\infty \dd r \int_0^\infty \dd r'\,
\Tr\bigl[\alpha_x G(r, r'; \mathbf{k}_\parallel, z_1)\,\alpha_y G(r', r; \mathbf{k}_\parallel, z_2)\bigr].
\label{eq:app_Kxy_def}
\end{equation}
The bulk $G_0 G_0$ trace vanishes by parity. Integrating the cross and reflected exponentials over $r, r' \in [0, \infty)$ and taking the Dirac trace gives ($\kappa_j \equiv \kappa(k_\parallel, z_j)$)
\begin{equation}
K_{xy}^{\mathrm{odd}}(\mathbf{k}_\parallel; z_1, z_2)
= \frac{\ii m_5 (z_2 - z_1)(\kappa_1 + \kappa_2 + m_4)}{\kappa_1\kappa_2(\kappa_1 + \kappa_2)(\kappa_1 + m_4)(\kappa_2 + m_4)}.
\label{eq:app_Kxy_exact}
\end{equation}

Setting $s = \kappa_1 + \kappa_2$, $\Delta = z_2^2 - z_1^2$, and $u = s^2 + 2 m_4 s$ simplifies the momentum measure and denominator:
\begin{align}
\frac{\dd(k_\parallel^2)}{\kappa_1\kappa_2 s} &= \frac{2\,\dd s}{s^2},
\label{eq:app_kpar_subst}\\
(\kappa_1 + m_4)(\kappa_2 + m_4) &= \frac{u^2 - \Delta^2}{4 s^2},
\label{eq:app_kpar_prod}\\
\frac{u - \Delta}{u + \Delta} &= \frac{\kappa_2 + m_4}{\kappa_1 + m_4}.
\label{eq:app_kpar_limits}
\end{align}
With $\dd u = 2(s + m_4)\,\dd s$ and $\kappa_{j,0} \equiv \kappa(0, z_j)$, integrating over $k_\parallel^2 \in [0, \infty)$ yields
\begin{equation}
\begin{aligned}
\int_0^\infty \dd(k_\parallel^2)\,
\frac{\kappa_1 + \kappa_2 + m_4}{\kappa_1\kappa_2(\kappa_1 + \kappa_2)(\kappa_1 + m_4)(\kappa_2 + m_4)}
&= \int_{u_0}^\infty \frac{4\,\dd u}{u^2 - \Delta^2} \\[0.3em]
&= \frac{2}{z_2^2 - z_1^2}\ln\!\left(\frac{\kappa_{1,0} + m_4}{\kappa_{2,0} + m_4}\right).
\end{aligned}
\label{eq:app_kpar_integral}
\end{equation}
Substituting Eqs.~\eqref{eq:app_Kxy_exact} and~\eqref{eq:app_kpar_integral} into Eq.~\eqref{eq:app_Pi3d_def} gives the exact bosonic Matsubara sum
\begin{equation}
\theta_{\eff}^{\opt,\mathrm{3D}}(\theta, \ii\Omega_m, T, \mu)
= 2\pi m_5 T \sum_{n=-\infty}^{\infty}
\frac{\ln(\kappa_{1,0} + m_4) - \ln(\kappa_{2,0} + m_4)}{z_2^2 - z_1^2}.
\label{eq:app_theta_opt_mats}
\end{equation}
Taking $z_2 \to z_1$ \emph{before} summing immediately recovers the static series~\eqref{eq:theta_eff_mu_mats}.

For $\Omega_m \neq 0$, the even function
\begin{equation}
g(z) \equiv \ln\!\left(\sqrt{|m|^2 - z^2} + m_4\right)
\label{eq:app_gz_def}
\end{equation}
is analytic off the real axis with branch-cut discontinuity $-\im g(E + \ii 0^+) = \phi(E; \theta)$ (Eq.~\eqref{eq:phi_3d_def}):
\begin{equation}
\im g(E + \ii 0^+) =
\begin{cases}
-\pi, & |m_5| < E < |m|,\; m_4 < 0, \\[0.2em]
-\operatorname{atan2}\!\left(\sqrt{E^2 - |m|^2},\,m_4\right), & E > |m|.
\end{cases}
\label{eq:app_gz_branch}
\end{equation}
A subtracted Cauchy dispersion relation gives
\begin{equation}
\frac{g(z_1) - g(z_2)}{z_2^2 - z_1^2}
= \frac{1}{\pi}\int_0^\infty \dd E\,\frac{2 E\,\phi(E; \theta)}{(E^2 - z_1^2)(E^2 - z_2^2)}.
\label{eq:app_cauchy_g}
\end{equation}
Performing the fermionic Matsubara sum via Eq.~\eqref{eq:app_mats_bubble} and continuing $\ii\Omega_m \to \hbar\omega + \ii\Gamma$ directly yields Eqs.~\eqref{eq:sigma_opt_3d_def}--\eqref{eq:theta_opt_3d_exact}. Finally, using the distributional derivative
\begin{equation}
\frac{\dd\phi(E; \theta)}{\dd E}
= \pi\,\Theta(-\cos\theta)\,\delta(E - |m_5|)
+ \frac{|m|\cos\theta\,E}{\sqrt{E^2 - |m|^2}\,(E^2 - |m|^2\sin^2\theta)}\,\Theta(E - |m|),
\label{eq:app_dphi_dE}
\end{equation}
integrating $\dd E/E^2$ by parts as $\omega \to 0, \Gamma \to 0^+$ yields Eq.~\eqref{eq:theta_eff_mu_sw} plus the Fermi-surface term~\eqref{eq:ibp_3d_identity}.

\section{Simplified Reference Tables}
\label{app:exp_tables}

\begingroup
\setcounter{table}{0}
\renewcommand{\thetable}{C.\arabic{table}}
\renewcommand{\theHtable}{C.\arabic{table}}
\renewcommand{\arraystretch}{1.15}
\setlength{\floatsep}{6pt plus 1.5pt minus 1.5pt}
\setlength{\textfloatsep}{7pt plus 1.5pt minus 1.5pt}
\setlength{\intextsep}{6pt plus 1.5pt minus 1.5pt}
\setlength{\abovecaptionskip}{5pt}
\setlength{\belowcaptionskip}{2pt}

This appendix gathers a compact symbol glossary (Table~\ref{tab:symbols}) together with simplified reference tables of representative Regime~III numerical values (Table~\ref{tab:regime3_vals}), magnetic order-parameter reversal across symmetry classes (Table~\ref{tab:M_platforms}), illustrative order-of-magnitude dual-channel scales (Table~\ref{tab:dual_channel_signals}), representative candidate material classes (Table~\ref{tab:materials_roadmap}), and a qualitative overview of all twelve proposed signatures (Table~\ref{tab:master_ranking}).

\begin{table}[!htbp]
\centering
\footnotesize
\setlength{\tabcolsep}{4.0pt}
\begin{tabular}{@{}>{\raggedright\arraybackslash}p{1.9cm}>{\raggedright\arraybackslash}p{7.6cm}>{\raggedright\arraybackslash}p{3.8cm}@{}}
\toprule
\textbf{Symbol} & \textbf{Definition / Meaning} & \textbf{Range / Units} \\
\midrule
$m$, $\theta$, $\epsilon$ & Bulk mass $m = m_4 + \ii m_5 = |m|\,\ee^{\ii\theta}$; $\epsilon = \pi - \theta$ near $\pi$ & $|m| > 0$, $\theta \in (-\pi, \pi)$ \\
$x$, $\omega_n$, $z_n$ & Thermal ratio $|m|/(\pi k_B T)$; $(2n{+}1)\pi k_B T$; shifted index $z_n$ & $n \ge 0$, $\re z_n > 0$ \\
$f_{\mathrm{odd}}$, $f_{\mathrm{even}}$ & Thermal occupancy weights odd/even in $E$ (even/odd in $\mu$) & $(-1, 1)$ \\
$v_F$, $\beta_F$ & Material Dirac speed; bulk Fermi speed $\sqrt{\mu^2 - |m|^2}/|\mu|$ & $\sim 4\text{--}5\times 10^5\,\mathrm{m/s}$; $(0, 1)$ \\
$\mathcal{P}_{\mathrm{bc}}$ & Vacuum boundary involution $\ii\alpha_z\beta$ ($\tau_3 \otimes \sigma_2$ for $N \ge 1$) & $\mathcal{P}_{\mathrm{bc}}^2 = \mathbb{I}_4$ \\
$\mathcal{U}$, $\mathcal{W}$ & Higher-Landau-level unitaries $\tau_2 \otimes \sigma_1$ and $\tau_2 \otimes \sigma_3$ & $4\times 4$ unitary \\
$R_{\stat}$, $R_{\homog}$, $R_{\opt}$ & 2D Hall ratios normalized to $\sigma_{xy}(0) = [e^2/(2h)]\sgn(m_5)$ & Dimensionless \\
$\mathbf{M}$ vs.\ $M$ & Boldface vector magnetic order parameter vs.\ italic lattice mass & See Table~\ref{tab:M_platforms} \\
$c_q^{(1)}$, $c_g$, $c_{\mathrm{film}}$ & Single-surface quantum, gate, and internal slab capacitances & $\mathrm{F/m}^2$ \\
$S_{\mathrm{gate}}$, $S_{\ax}$ & Electrostatic transfer factors (grounded vs.\ floating slab) & $(0, 1]$ \\
\bottomrule
\end{tabular}
\caption{Compact glossary of core symbols used in the text.}
\label{tab:symbols}
\end{table}

\begin{table}[!htbp]
\centering
\footnotesize
\setlength{\tabcolsep}{7.5pt}
\begin{tabular}{@{}cccccc@{}}
\toprule
$|\mu|/|m|$ & $\beta_F$ & $\theta_\star/\pi$ & $|\theta_{\eff}^{\stat}|_{\max}/\pi$ & $\theta_{\eff}^{\stat}(0.75\pi)/\pi$ & $\theta_{\eff}^{\stat}(0.85\pi)/\pi$ \\
\midrule
$1.0001$ & $0.014$ & $0.462$ & $0.425$ & $-0.246$ & $-0.148$ \\
$1.10$   & $0.417$ & $0.318$ & $0.135$ & $-0.124$ & $-0.083$ \\
$1.50$   & $0.745$ & $0.273$ & $0.047$ & $-0.046$ & $-0.035$ \\
$2.00$   & $0.866$ & $0.261$ & $0.023$ & $-0.023$ & $-0.018$ \\
$5.00$   & $0.980$ & $0.252$ & $0.003$ & $-0.003$ & $-0.003$ \\
\bottomrule
\end{tabular}
\caption{Representative zero-temperature bulk-metallic (Regime~III, $|\mu| > |m|$) values from the exact closed form~\eqref{eq:regime3_arctan}.}
\label{tab:regime3_vals}
\end{table}

\begin{table}[!htbp]
\centering
\footnotesize
\setlength{\tabcolsep}{4.5pt}
\begin{tabular}{@{}>{\raggedright\arraybackslash}p{4.1cm}>{\raggedright\arraybackslash}p{3.0cm}>{\raggedright\arraybackslash}p{4.0cm}>{\raggedright\arraybackslash}p{2.2cm}@{}}
\toprule
\textbf{Symmetry Class} & \textbf{Order Parameter} & \textbf{Conceptual Reversal} & \textbf{Reversed Quantity} \\
\midrule
Uniform FM / QAH / odd-layer $\mathrm{MnBi}_2\mathrm{Te}_4$ & Remanent magnetization $\mathbf{M}$ & Reversing static out-of-plane magnetization & $I_{\mathrm{meas}}$, $\theta_F$ \\
Antiparallel dual-cap sandwich & Cap pair $(\mathbf{M}_t, -\mathbf{M}_b)$ & Simultaneous reversal of both cap moments & $P_z$, $I_{\mathrm{diff}}^{\ax}$ \\
Even-layer AFM ($\mathrm{MnBi}_2\mathrm{Te}_4$, $\mathrm{Mn}_2\mathrm{Bi}_2\mathrm{Te}_5$) & Staggered N\'eel vector $\mathbf{n}$ & Material-specific domain selection & $P_z$, $I_{\mathrm{diff}}^{\ax}$, $\delta\theta$ \\
\bottomrule
\end{tabular}
\caption{Physical meaning of the magnetic order parameter $\mathbf{M}$ entering the symmetry projection~\eqref{eq:M_antisym_mu}.}
\label{tab:M_platforms}
\end{table}

\begin{table}[htbp]
\centering
\footnotesize
\setlength{\tabcolsep}{5.8pt}
\begin{tabular}{@{}cccccccc@{}}
\toprule
$|m_5|$ (meV) & $T$ (K) & $R_{\stat}$ & $R_{\homog}$ & $R_{\homog}/R_{\stat}$ & $I_{\mathrm{meas}}^{(g=1)}$ (pA) & $I_{\mathrm{diff}}^{\ax}$ (pA) & $\theta_F$ (mrad) \\
\midrule
1.0 & 2  & 0.99 & 1.00 & 1.01 & 0.73 & 0.29 & 3.47 \\
1.0 & 5  & 0.82 & 0.95 & 1.16 & 0.57 & 0.24 & 3.31 \\
1.0 & 10 & 0.52 & 0.81 & 1.54 & 0.32 & 0.15 & 2.80 \\
1.0 & 20 & 0.28 & 0.59 & 2.10 & 0.14 & 0.08 & 2.06 \\
\midrule
3.0 & 5  & 1.00 & 1.00 & 1.00 & 0.73 & 0.29 & 3.47 \\
3.0 & 15 & 0.82 & 0.95 & 1.16 & 0.52 & 0.24 & 3.31 \\
3.0 & 20 & 0.70 & 0.91 & 1.29 & 0.40 & 0.20 & 3.14 \\
3.0 & 40 & 0.41 & 0.72 & 1.76 & 0.16 & 0.12 & 2.50 \\
\bottomrule
\end{tabular}
\caption{Illustrative order-of-magnitude dual-channel thermal scales for a $(100\,\mu\mathrm{m})^2$ film ($B_0 = 1\,\mathrm{mT}$, $f = 300\,\mathrm{Hz}$, $v_F = 5\times 10^5\,\mathrm{m/s}$, $n_s = 3.2$, $I_0 \approx 0.73\,\mathrm{pA}$). Grounded dual-gate currents use $d_{\mathrm{ox}} = 30\,\mathrm{nm}$, $\varepsilon_{\mathrm{ox}} = 4$; floating antiparallel currents use $d_{\mathrm{TI}} = 50\,\mathrm{nm}$, $\varepsilon_{\mathrm{TI}} = 50$, $d_{\mathrm{ox}} = 15\,\mathrm{nm}$, and $\varepsilon_{\mathrm{ox}} = 20$. These surface-model scales are not estimates of a bulk-continuum offset. Currents scale linearly with area $A$; single-surface films have half the bare current and optical reference scales, with their own transfer factor.}
\label{tab:dual_channel_signals}
\end{table}

\begin{table}[htbp]
\centering
\footnotesize
\setlength{\tabcolsep}{3.8pt}
\begin{tabular}{@{}>{\raggedright\arraybackslash}p{4.0cm}ccc>{\raggedright\arraybackslash}p{4.5cm}@{}}
\toprule
\textbf{Representative Material Class} & $|m|$ (meV) & $|m_5|$ (meV) & $T_{\mathrm{ord}}$ (K) & \textbf{Symmetry / Primary Theoretical Role} \\
\midrule
Cr/V-$(\mathrm{Bi,Sb})_2\mathrm{Te}_3$ (QAH) & $\sim 100$ & $0.5\text{--}3$ & $15\text{--}35$ & Parallel surface gaps; 2D curve $F(R_{\stat})$ \& $\mu$-sweep \\
$\mathrm{Bi}_2\mathrm{Se}_3$ / FM bilayer & $\sim 150$ & $0.5\text{--}2$ & $65\text{--}550$ & Surface exchange gap; 2D thermal laws \\
Odd-layer $\mathrm{MnBi}_2\mathrm{Te}_4$ & $\sim 90$ & $1\text{--}5$ & $\sim 20\text{--}24$ & Intrinsic QAH; parallel dual-channel tests \\
\midrule
Antiparallel tricolor sandwich & $\sim 100$ & $1\text{--}3$ & $15\text{--}35$ & Zero net moment; floating $S_{\ax}$ \& cap-depth slope \\
Even-layer $\mathrm{MnBi}_2\mathrm{Te}_4$ & $\sim 90$ & $m_5(T)\to 0$ & $\sim 24$ & $\theta = \pi$ pinned by $\mathcal{T}\tau_{1/2}$; axion mode \cite{QiuEtAl2025} \\
$\mathrm{Mn}_2\mathrm{Bi}_2\mathrm{Te}_5$ (pred.) / $\mathrm{EuIn}_2\mathrm{As}_2$ & $\sim 40\text{--}60$ & Bulk AFM & $16\text{--}30$ & Generic angle proposed for the former; inversion pins $\theta=\pi$ in the cited phases of the latter \\
\midrule
$\mathrm{BiTl(S}_{1-\delta}\mathrm{Se}_\delta)_2$, $\mathrm{ZrTe}_5$ & $2\text{--}15$ & Non-magnetic & --- & Small bulk gap; would need bulk $\mathcal{P},\mathcal{T}$ breaking \\
\bottomrule
\end{tabular}
\caption{Representative candidate material classes discussed in the literature ($v_F \sim 3.5\text{--}5.0\times 10^5\,\mathrm{m/s}$).}
\label{tab:materials_roadmap}
\end{table}

\begin{table}[htbp]
\centering
\footnotesize
\setlength{\tabcolsep}{3.5pt}
\begin{tabular}{@{}>{\raggedright\arraybackslash}p{2.35cm}>{\raggedright\arraybackslash}p{3.45cm}>{\raggedright\arraybackslash}p{3.75cm}>{\raggedright\arraybackslash}p{3.70cm}@{}}
\toprule
\textbf{Sector} & \textbf{Proposed Signature} & \textbf{Theoretical Prediction} & \textbf{Main Conceptual Caveat} \\
\midrule
2D Surface & Low-$T$ dual-channel $\mu$-sweep & $R_{\stat} \to 0$ vs.\ $R_{\homog} = |m_5|/|\mu|$ & Metallic $c_q$; weak non-quantizing $B_0$ \\
2D Surface & Thermal dual-channel sweep & Universal curve $R_{\homog} = F(R_{\stat})$ & Requires $f \ll f_{\mathrm{eq}}$ and $S_{\mathrm{gate}}$ removal \\
Interface & Floating antiparallel slab & Differential $I_{\mathrm{diff}}^{\ax}$; $\theta_K \propto (k_0 d_{\mathrm{TI}})^2$ & Severe thin-film optical cancellation \\
Interface & Graded-cap dipole slope & Linear $\frac{1}{2} - \frac{\epsilon}{\pi}\frac{d_m}{d_{\mathrm{TI}}}$ vs.\ $d_m$ & Needs genuine cap pseudoscalar $m_5^0$ \\
Bulk mass & Gate-induced sign reversal & $\sigma_{xy}^{\stat} = -\frac{e^2}{2h}\frac{\epsilon}{\pi} < 0$ vs.\ $\sigma_{xy}^{\homog} > 0$ & Specified boundary; resolved face; bulk $\mathcal{P},\mathcal{T}$ breaking \\
Bulk mass & Full $2\pi$ mass-phase cycle & Global winding; high-$T$ $\sin\theta$ law & Both mass components controlled; lattice corrections \cite{CompanionV5} \\
Dynamical & Susceptibility $\chi_\theta(T)$ flip & Sign flip \& pure $2\omega_d$ at $\theta_{\mathrm{peak}}(T)$ & Requires bulk $\theta_0 \neq \pi$ and slow $\delta\theta(t)$ \\
Dynamical & Axion polariton quenching & Stop band $\Delta_{\mathrm{AP}}(T) \propto G(|m|/T)^2$ & Retarded coupling and damping at high $T$ \\
Complementary & Surface thermal Hall plateau & $\kappa_{xy}^{\mathrm{plat}} \approx 2.3\,\mathrm{pW/K}$ per meV & Phonon/magnon thermal backgrounds \\
Complementary & Cavity / nanopore dyon & Core charge $-0.5\,e$ per $\Phi_0$ & Sensitive to microscopic core states \\
Complementary & Nanowire compactification & Periodic AB flux response & Tiny single-wire flux ($\sim 10^{-8}\,\Phi_0$) \\
Complementary & Static image monopole & $B_{\img} \lesssim 70\,\mathrm{nT}$ ($\sim 1\,\mu\Phi_0$) & Tip charge limited by band bending \\
\bottomrule
\end{tabular}
\caption{Qualitative summary of the twelve theoretical signatures discussed in the text, grouped by physical sector together with the primary theoretical caveat for each.}
\label{tab:master_ranking}
\end{table}

\clearpage
\endgroup

\clearpage
{\footnotesize\linespread{1}\selectfont\raggedright
}

\end{document}